\pdfoutput=1
\documentclass[11pt,letterpaper]{article}

\usepackage[T1]{fontenc}
\usepackage{lmodern}
\usepackage[margin=1in]{geometry}
\usepackage[round,authoryear]{natbib}
\usepackage{authblk}
\usepackage{amssymb}
\usepackage{amsmath}
\usepackage{amsthm}
\usepackage{bm}
\usepackage{booktabs}
\usepackage{enumitem}
\usepackage{algorithm}
\usepackage{algorithmic}
\usepackage{graphicx}
\usepackage{tabularx}
\usepackage{array}
\usepackage{xcolor}

\makeatletter
\renewcommand\appendix{\par
  \setcounter{section}{0}%
  \setcounter{subsection}{0}%
  \setcounter{equation}{0}%
  \setcounter{figure}{0}%
  \setcounter{table}{0}%
  \gdef\thesection{Appendix~\@Alph\c@section}%
  \gdef\theequation{\@Alph\c@section.\arabic{equation}}%
  \gdef\thefigure{\@Alph\c@section.\arabic{figure}}%
  \gdef\thetable{\@Alph\c@section.\arabic{table}}%
  \gdef\theHequation{app.\@Alph\c@section.\arabic{equation}}%
  \gdef\theHfigure{app.\@Alph\c@section.\arabic{figure}}%
  \gdef\theHtable{app.\@Alph\c@section.\arabic{table}}%
  \@addtoreset{equation}{section}}
\makeatother

\usepackage{hyperref}
\usepackage{siunitx}
\definecolor{linkblue}{RGB}{0,70,140}
\hypersetup{colorlinks=true, linkcolor=linkblue, citecolor=linkblue,
  urlcolor=linkblue, pdftitle={Seeing through a coupling: solvability and
  identifiability of multiphysical inverse problems},
  pdfauthor={Xinran Shi, Juner Zhu}}
\newlength{\widetab}
\ifdim\widetab<\textwidth \fi
\newcolumntype{L}[1]{>{\raggedright\arraybackslash\hsize=#1\hsize}X}

\theoremstyle{plain}

\theoremstyle{definition}

\theoremstyle{remark}

\newcommand{\shid}{\mathrm{h}}
\newcommand{\sobs}{\mathrm{o}}
\newcommand{\smeas}{\mathrm{m}}
\newcommand{\body}{\mathcal{B}}
\newcommand{\timeint}{\mathcal{T}}
\newcommand{\obs}{\mathcal{O}}
\newcommand{\reg}{\mathcal{R}}
\newcommand{\lag}{\mathcal{L}}
\newcommand{\adj}[1]{#1^{\ast}}

\newcommand{\Pad}{P_{\mathrm{ad}}}

\newcommand{\Dten}{\mathbf{D}}
\newcommand{\Oten}{\bm{\Omega}}
\newcommand{\Iden}{\mathbf{I}}
\newcommand{\Cten}{\mathbb{C}}
\newcommand{\nvec}{\mathbf{n}}
\newcommand{\eig}{\bm{\varepsilon}^{\ast}}
\newcommand{\pd}[2]{\frac{\partial #1}{\partial #2}}
\newcommand{\symgrad}{\nabla^{s}}

\begin{document}

\title{Seeing through a coupling: solvability and identifiability of multiphysical inverse problems}

\author{Xinran Shi}
\author{Juner Zhu\thanks{Corresponding author. Email: \href{mailto:j.zhu@northeastern.edu}{j.zhu@northeastern.edu}}}
\affil{Department of Mechanical and Industrial Engineering, Northeastern University, 360 Huntington Avenue, Boston, MA 02115, USA}
\date{}

\maketitle

\begin{abstract}
Many measurements infer a hidden field from an observable one through a
constitutive coupling: temperature from the height of a liquid column,
stress from photoelastic fringes, lithium concentration from the
deformation of an electrode particle. We analyse such inverse problems
with the adjoint method and show that the mathematical structure of the
adjoint problem can be read off from the physics of the coupling.
Expansion of a free body gives an algebraic coupling; the same expansion
in a constrained body, where a non-uniform eigenstrain is incompatible,
gives an elliptic equilibrium problem; a stress-dependent surface
reaction of Arrhenius type gives a two-way coupling whose feedback is a
rank-one correction confined to the boundary; and an observable with its
own dynamics, such as temperature under infrared observation, gives a
backward-in-time parabolic problem. Identifiability then follows from
the adjoint gradient, which sees a coefficient tensor only through
rank-one tensors built from the adjoint field and the gradient of the
field the coefficient multiplies. Two physically distinct blind spots
result. When lithium enters through a single face, a transverse
eigenstrain compensated by a Poisson-weighted reduction along the
gradient produces exactly no displacement and is invisible to any
measurement. When the state is symmetric, anisotropy is not hidden by
the symmetry of the fields but by symmetry of the measurement: a
full-field measurement detects it, while a radially averaged one cannot.
The analysis is illustrated on one-way and two-way coupled
chemo-mechanical problems with verified discrete adjoints, where it also
exposes a practical hazard: neglecting a stress-dependent flux biases a
recovered material coefficient by $14\%$ while the inversion converges
normally and reports an uncertainty some two hundred times smaller.

\end{abstract}

\section{Introduction}\label{sec:introduction}

A thermometer does not directly measure temperature. It measures the
height of a column of liquid, and returns a temperature because the two quantities are related by a physical relation, known as thermal expansion, that is calibrated independently.
A piezoelectric load cell does not directly measure force either. It
measures the electric charge that the force induces on the faces of a
crystal, and returns a force through the piezoelectric coefficient. In
both instruments the quantity of interest is hidden, a different
quantity is observed, and a physical coupling between the two,
calibrated in advance, makes the inference possible.
Table~\ref{tab:examples} lists further instances, ordered by how much of
the observable the data record. A more comprehensive table of multiphysical coupling effects can be found in recent publication \citep{jiao_multiphysical_2026}.

\begin{table}[h!]
  \centering
  \renewcommand{\baselinestretch}{1.0}\footnotesize
  \setlength{\tabcolsep}{3.5pt}
  \renewcommand{\arraystretch}{1.15}
  \caption{Inferences of a hidden quantity from an observable one,
    ordered by how much of the observable the data record.}
  \label{tab:examples}
  \vspace{12 pt}
  \begin{tabularx}{\textwidth}{@{}L{1.18} L{0.92} L{1.02} L{0.88} L{1.00}@{}}
    \toprule
    Setting & Hidden & Coupling & Observable & Data recorded \\
    \midrule
    Liquid-in-glass thermometer \citep{david_liquid--glass_2005}
      & temperature & thermal expansion & column height
      & one reading \\[2pt]
    Thermocouple
      & temperature & Seebeck effect & voltage
      & one signal over time \\[2pt]
    Piezoelectric load cell
      & force & piezoelectric effect & electric charge
      & one signal over time \\[2pt]
    Compressed cell stack
      \citep{cannarella_state_2014, fang_mechano-electrochemical_2025}
      & lithium state & constrained electrode swelling
      & stack force & one force over time \\[2pt]
    Photoelasticity \citep{ramesh_digital_2002}
      & stress & stress-induced birefringence & fringe pattern
      & full field \\[2pt]
    \emph{Operando} particle imaging
      \citep{ulvestad_topological_2015, ihuaenyi_learning_2025}
      & lithium concentration & intercalation eigenstrain & strain field
      & full field, few instants \\[2pt]
    Infrared thermography \citep{jung_correlative_2019}
      & heat source & heat conduction & surface temperature
      & full surface over time \\
    \bottomrule
  \end{tabularx}
\end{table}

The same multiphysical structure recurs throughout the electrochemo-mechanics
and mechano-electrochemistry of energy materials and systems, with the roles
shifted. A load cell generates an electrical signal when mechanically loaded;
a battery electrode deforms mechanically during electrochemical
operation~\citep{ipers_rapid_2024,jiao_modeling_2026}, and the
mechano-electrochemical coupling is no longer a calibrated property of an
instrument but part of the material behavior to be
determined~\citep{deng_correlative_2022}. The stack force on a confined pouch
cell records the swelling of all its electrodes as a single number at each
instant, and has been used to read the state of charge and the state of
health of the cell~\citep{cannarella_state_2014,
fang_mechano-electrochemical_2025, mohtat_differential_2020}. That force is
often recorded with a load cell, so the instrument's calibrated coupling
reads out the battery's uncalibrated one. The swelling of an electrode stems
from the chemo-mechanical expansion of its individual active particles.
Coherent X-ray diffraction resolves the strain field inside a single
electrode particle during operation~\citep{ulvestad_topological_2015}, and
strain fields of this kind have been used to infer the lithium concentration
and the transport laws that produced them~\citep{ihuaenyi_learning_2025}.
What distinguishes these cases is less the coupling than the measurement: a
single reading of a thermometer, one integrated force over time on a cell
stack, a full strain field at a few instants in a single particle. Which of
these an experiment records is usually decided by cost and the equipment
available, yet it decides what the experiment can reveal.

Such inferences now go well beyond the thermometer, which depends solely
on single readings of scalar quantities. Reaction kinetics
have been learned pixel by pixel from X-ray videos of battery
particles~\citep{zhao_learning_2023}. The chemo-mechanical coupling
itself (the relation between lithium composition and eigenstrain)
has been learned from correlative images that record composition and
lattice strain in the same particle, confirming Vegard's law at the
nanoscale~\citep{deng_correlative_2022}. Moreover, the chemical constitutive
laws of an electrode particle, namely its diffusivity, chemical potential and
exchange current as a function of concentration, have been learned
from strain-field images alone, with the concentration inferred rather
than measured, by PDE-constrained
optimization~\citep{ihuaenyi_learning_2025}. Across these three studies the
hidden quantity in electrochemistry is observed less and less directly: it is measured in the
first, measured alongside the strain in the second, and inferred from the
strain alone in the third.

In experimental solid mechanics, the identification of constitutive
parameters from full-field measurements has matured into a discipline of
its own, with finite element model updating, the virtual fields method
and integrated digital image correlation among its established
tools~\citep{avril_overview_2008, grediac_virtual_2006, hild_digital_2006}.
Applied to a battery material, digital image correlation across five
stress states has shown that lithium foil, although isotropic in its
plane, is strongly anisotropic through its thickness, and has supported a
rate-dependent anisotropic plasticity model that predicts all
five~\citep{sedlatschek_large-deformation_2021}. Recent work has brought
numerically exact sensitivities to both finite element model updating
and the virtual fields method for finite-strain
elastoplasticity~\citep{kumar_comparative_2025}, extracted viscoelastic
properties from full-field deformation by machine
learning~\citep{wei_machine_2026}, and identified spatially
heterogeneous elastic and viscoelastic properties with a data-driven
approach~\citep{salahshoor_data-driven_2026}. Moreover, the inference of constitutive relations has been
formulated as PDE-constrained optimization with adjoint sensitivities,
first for full-field observations~\citep{akerson_learning_2025} and then
for the force history of dynamic indentation, where distinct parameter
sets were found to reproduce the measured force equally
well~\citep{akerson_learning_2026}. These developments show that
parameters can be recovered from field data, and the last shows that
they are not always recovered uniquely.
Natural questions that precede every such inversion remain to be answered:
what can a given experiment see? Which parameters does a measurement determine,
which does it leave undetermined, and why?

The adjoint method~\citep{cao_adjoint_2003, givoli_tutorial_2021,
bradley_pde-constrained_2024} gives these questions a precise answer. A
change in a parameter can be learned or identified only if it changes the
residual between the prediction and the data. The adjoint delivers the
gradient of the data misfit with respect to all parameters at once, at the
cost of one additional solve. In this gradient, the condition of
identifiability takes a concrete and physical form: what the measurement
asks, carried by the adjoint field, multiplies what the physics provides,
the gradient of the field on which the parameter acts. If this product
vanishes for every possible residual, the parameter becomes invisible, and
even a converged inversion cannot reveal it: the optimizer may stop, the
residual may be small, and the gradient may still pass every verification
test. A second question is independent of identifiability and logically
prior to it: whether the adjoint problem can be solved at all. In the
present study, we show that both questions, of solvability and
identifiability, are answered by the physical structure of the coupling
between the hidden and the observable fields. The mechanism of the
coupling fixes the mathematical
type of the adjoint problem that carries information from the observable
field back to the hidden one. Examples of such mechanisms include free or constrained expansion, a
stress-dependent reaction and transient conduction. It thereby determines whether, and how far
into the body, information from the sensors can travel. The geometry of
the forward fields and of the measurement then decides which parameters
that information reaches.

Identifiability is a classical notion~\citep{bellman_structural_1970},
and in experimental mechanics it has been pursued chiefly through the
design of tests. The sheet-metal forming community met the problem early:
once a tensile specimen necks, the deformation is no longer uniform and
the stress no longer uniaxial, so the hardening at large strains cannot be
read directly from the force--elongation curve. Identifying it has been a
classical problem ever since, from Bridgman's correction of the stress in
the neck~\citep{bridgman_studies_1952} to inverse methods that exploit the
full strain field in the necking
zone~\citep{kajberg_characterisation_2004, coppieters_identification_2011,
coppieters_identification_2014, kim_characterization_2013}, extended to
rate-dependent metals~\citep{knysh_identification_2017,
zhu_rate-dependent_2016} and to the anisotropic plasticity of dual-phase
steel sheets~\citep{zhu_influence_2014}. More generally, specimen
geometries, loadings and measurement settings are now chosen,
increasingly by simulating the entire identification chain in advance,
so that the measured fields are sensitive to the parameters
sought~\citep{rossi_use_2012, pierron_towards_2021, ihuaenyi_seeking_2024}.
The information content of a test has been quantified directly, through
the entropy of the stress states it explores, and specimens have been
optimized to maximize it~\citep{ihuaenyi_mechanics_2025, ihuaenyi_informatics-driven_2026}, to the point of
characterizing a material from a single
test~\citep{ihuaenyi_mechanics_2026}.

All of this work concerns mechanical parameters inferred from mechanical
fields. In the multiphysics setting considered here the parameters
belong to one physics --- transport and reaction in an electrode --- and
the measurement to another, so that sensitivity must cross the coupling
between them before it reaches the parameters. The chemo-mechanics of
intercalation electrodes, developed extensively in this journal and
elsewhere~\citep{christensen_mathematical_2006, zhang_numerical_2007,
cheng_evolution_2009, bower_finite_2011, anand_cahn-hilliard-type_2012,
cogswell_coherency_2012}, supplies that coupling; what can be inferred
through it has received much less attention. The adjoint method itself
is standard in PDE-constrained optimization~\citep{hinze_optimization_2009},
and the same backward sweep is familiar as backpropagation in the
training of neural networks~\citep{rumelhart_learning_1986,chen_neural_2018} and as the adjoint-state method of seismic
imaging~\citep{tarantola_inversion_1984, plessix_review_2006}. What is new
here is the connection between the physical mechanism of a multiphysics
coupling and the two properties that decide the outcome of an inverse
problem: whether it can be solved, and what it can identify.

The paper is organized around these two properties.
Section~\ref{sec:formulation} formulates the problem of recovering the
parameters of a hidden field from measurements of an observable one.
Section~\ref{sec:adjoint} derives the adjoint system and shows that its
solvability is governed by a single operator, the coupling Jacobian
corrected for feedback through the hidden field. Four couplings of
increasing complexity then show how the physics fixes the type of that
operator: the linear coupling of a thermometer, diffusion-induced
expansion of a constrained particle, a stress-dependent surface reaction
of Arrhenius type, and an observable with dynamics of its own.
Section~\ref{sec:identifiability} turns to identifiability. The gradient
sees a material tensor only through rank-one products of the two factors
identified above, and four ways of failing to learn follow, each traced
to one of them. The physics may provide nothing along some directions,
as when lithium enters a body through a single face; the measurement may
never ask about them, as when a symmetric measurement is used to probe an
anisotropic material; the physics may provide almost nothing, as near
the centre of an intercalating particle; or the model may itself be
wrong, in which case an inversion can return a biased answer with an
uncertainty far smaller than its error.
Section~\ref{sec:conclusions} draws the consequences for the design of
experiments.

\section{Problem formulation}\label{sec:formulation}

\subsection{Hidden and observable fields}\label{sec:hidden_observable}

\begin{figure}[htbp]
  \centering
  \includegraphics[width=\textwidth]{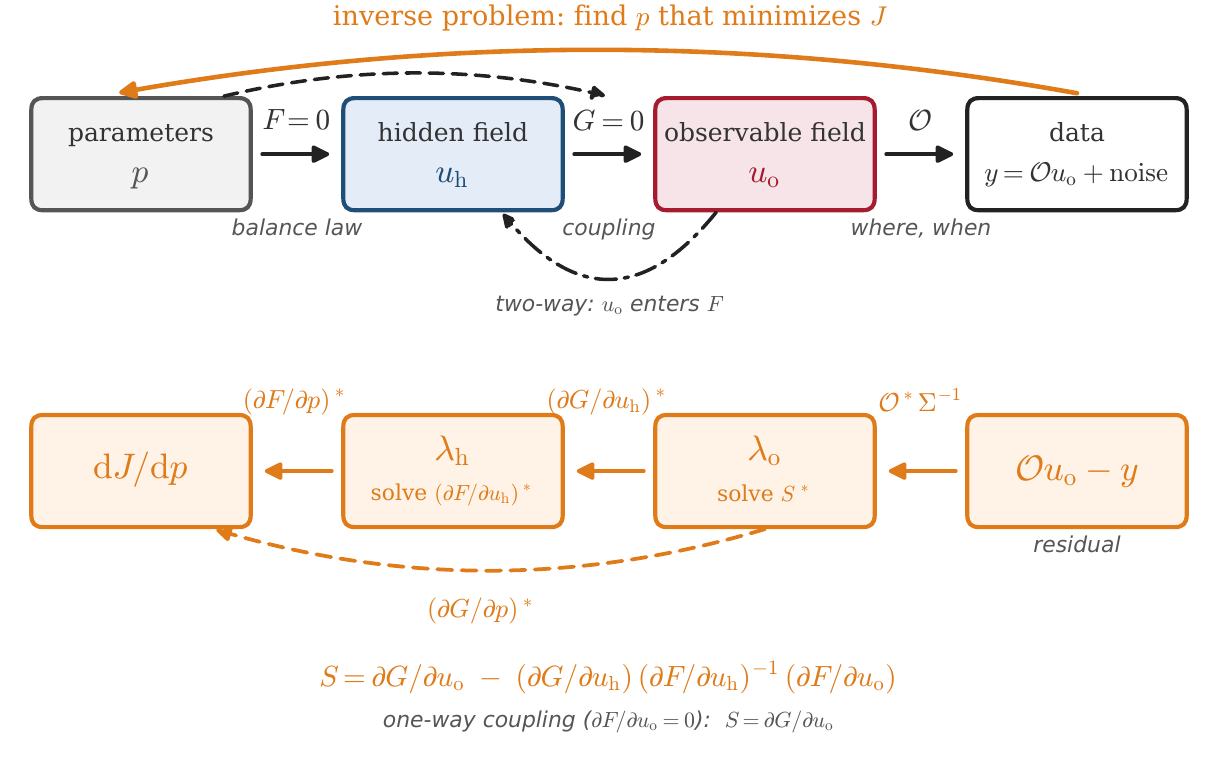}
  \caption{One structure behind every inference. Parameters determine the
  hidden field through the balance laws, $F = 0$; the hidden field
  determines the observable field through the coupling relations,
  $G = 0$; and an observation operator $\mathcal{O}$ records the
  observable field where and when it is measured. Parameters of the
  coupling also act on $G$ directly (dashed), and in two-way coupling
  the observable field also enters the balance laws (dash-dotted),
  closing a loop. The lower row is the adjoint, which runs the chain
  backward from the measurement residual and gives the gradient with
  respect to all parameters at once (Section~\ref{sec:adjoint}); each
  arrow applies the operator shown, and each box is a solve. The
  feedback of the observable field on the balance laws is absorbed into
  the Schur complement $S$, so that $\lambda_\sobs$ depends on all four
  coupling blocks; for one-way coupling, $\partial F/\partial u_\sobs = 0$
  and $S = \partial G/\partial u_\sobs$. Parameters of the coupling
  receive their sensitivity directly from $\lambda_\sobs$, through
  $(\partial G/\partial p)^{*}$.}
  \label{fig:chain}
\end{figure}

Let $\body \subset \mathbb{R}^d$ be the region occupied by the body: a
bounded Lipschitz domain, that is, a region of finite size whose boundary
may have corners and edges but is regular enough for the divergence
theorem to hold. Let $\timeint = (0,T)$ be the full time interval. We consider a \emph{hidden field} $u_\shid$, the quantity of
scientific interest, which cannot be measured directly, or only at
prohibitive cost, and an \emph{observable field} $u_\sobs$, a distinct
physical quantity that can. The inverse problem is to infer material
parameters $p$ --- and through them to reconstruct the hidden field ---
from measurements of $u_\sobs$ alone. Figure~\ref{fig:chain} shows the
structure of the problem. The parameters determine the hidden field
through the balance laws, collected as $F = 0$; the hidden field
determines the observable field through the coupling relations, collected
as $G = 0$; and an observation operator records the observable field
where and when it is measured. The parameters enter both $F$ and $G$: in
the particle of Section~\ref{sec:constrained}, for instance, the
diffusivity belongs to the balance law and the partial molar volume to
the coupling.

\subsection{Governing equations}\label{sec:governing}

Let $U_\shid$ and $U_\sobs$ be the sets of admissible hidden and
observable fields --- fields that satisfy the boundary and initial
conditions --- and let $P$ be the space of parameters, with $\Pad$ its
physically admissible subset, for instance positive diffusivities. The
forward problem is
\begin{align}
  F(u_\shid, u_\sobs, p) &= 0 \qquad \text{in } Z_\shid, \label{eq:F}\\
  G(u_\shid, u_\sobs, p) &= 0 \qquad \text{in } Z_\sobs, \label{eq:G}
\end{align}
where $Z_\shid$ and $Z_\sobs$ are the spaces in which the residuals of
the two equations are measured. Equation~\eqref{eq:F} is the balance law
whose principal unknown is the hidden field, such as a diffusion or a
heat-conduction equation. Equation~\eqref{eq:G} is the coupling relation
that determines the observable field from the hidden one. It may be a
constitutive law, as for thermal or intercalation expansion, or for the
entropic elasticity of a polymer network, whose stress depends on
temperature through the entropy of its chains; an equilibrium condition,
as for a body whose expansion is constrained; or, when the observable has
dynamics of its own, an evolution equation driven by the hidden field, as
for the temperature produced by the latent heat of a phase
transformation. In the last two cases $G$ contains a balance law of the
observable field itself --- of momentum or of energy --- which we include
in $G$, so that $F$ always refers to the hidden field. Subscripts are set
upright to mark the partition rather than an index; a discretization
parameter is written as a superscript.

The coupling is \emph{one-way} when
\begin{equation}\label{eq:oneway_cond}
  \pd{F}{u_\sobs} = 0 ,
\end{equation}
in which case the dependence is a chain,
\begin{equation}\label{eq:chain}
  p \;\longrightarrow\; u_\shid \;\;(\text{via } F = 0)
  \;\longrightarrow\; u_\sobs \;\;(\text{via } G = 0)
  \;\longrightarrow\; \text{data}.
\end{equation}
Thermal expansion is routinely treated this way in stress analysis: the
temperature drives the stress, while the influence of deformation on
conduction is neglected~\citep{drebushchak_thermal_2020}. When $F$ also
depends on $u_\sobs$ the coupling is \emph{two-way}, and the forward
problem is solved monolithically or by
iteration~\citep{felippa_partitioned_2001, kuttler_fixed-point_2008}. In
the electrochemical setting of Section~\ref{sec:arrhenius} the two-way
dependence enters only through a boundary condition, not through the bulk
equation, which confines the feedback to a rank-one correction.

\subsection{Observation and the inverse problem}\label{sec:observation}

Measurements usually do not access $u_\sobs$ in full. Let $Y$ be the data
space --- the set of all possible data records, equipped with an inner
product that measures their size, which makes it a Hilbert space --- and
let $\obs : U_\sobs \to Y$ be a bounded linear observation operator,
representing restriction to a measured spatial region
$\body_\smeas \subseteq \body$ and observation time window
$\timeint_\smeas \subseteq \timeint$, followed by sampling at the sensor
resolution. The observation operator encodes where and when the
observable is recorded. It is a physical choice of the experiment rather
than a detail of the analysis, and the settings of
Table~\ref{tab:examples} illustrate its three common forms: a value at
one point and one instant, as read from a thermometer; a resultant over a
boundary recorded in time, as for the force on a compressed cell stack;
and a field over the measured region at a few instants, as in X-ray
images of electrode particles. Respectively,
\begin{equation}\label{eq:obs_forms}
  \obs u_\sobs = u_\sobs(\mathbf{x}_0, t_0),
  \qquad
  (\obs u_\sobs)(t) = \int_{\Gamma} \nvec\cdot u_\sobs(\cdot,t)\,\nvec \; dA,
  \qquad
  (\obs u_\sobs)_k = u_\sobs(\cdot, t_k)\big|_{\body_\smeas},
\end{equation}
with $\mathbf{x}_0 \in \body_\smeas$ and $t_0 \in \timeint_\smeas$ the
location and instant of the reading,  $\Gamma \subset \partial\body$ the loaded face with outward unit normal $\nvec$, $t \in \timeint_\smeas$, and
$t_1 < \dots < t_K$ the imaging instants in $\timeint_\smeas$. In the second form the observed field is the stress, and
we take $u_\sobs$ to be the stress in that setting. The field $u_\sobs$
enters the data only through $\obs u_\sobs$; the hidden field enters only
through its influence on $u_\sobs$.

In this language, a transducer is an engineered coupling relation $G$,
which relates a quantity that is hard to measure to one that is easy to
measure~\citep{nye_physical_2012}. In an instrument such as a thermometer
or a load cell, $G$ is calibrated in advance, and only the hidden field is
unknown. In the inverse problems considered here, the parameters to be
determined sit inside the balance law $F$ and the coupling $G$
themselves.

The recorded data are
\begin{equation}\label{eq:data}
  y = \obs u_\sobs(p_{\mathrm{true}}) + \varepsilon ,
\end{equation}
where $p_{\mathrm{true}}$ denotes the true parameters and $\varepsilon$
the measurement noise, with covariance $\Sigma$. Neither
$p_{\mathrm{true}}$ nor the noise-free observation is known; only $y$ is.
Given $y$, we minimize
\begin{equation}\label{eq:objective}
  J(u_\sobs, p)
  = \tfrac12\,\bigl\langle \obs u_\sobs - y,\;
    \Sigma^{-1}(\obs u_\sobs - y) \bigr\rangle_Y + \reg(p)
  \qquad\text{subject to \eqref{eq:F}--\eqref{eq:G}},
\end{equation}
over $p \in \Pad$, with $\reg$ a possibly vanishing regularizer.

The notation in \eqref{eq:objective} is compact, and it is worth
unpacking. The difference $\obs u_\sobs - y$ is the \emph{residual}: what
the model predicts the instrument would record, for the current
parameters $p$, minus what it actually recorded. If the model and the
parameters were exact, the residual would be pure noise. The bracket
$\langle a, b\rangle_Y$ is the inner product of the data space, which
measures the size of the residual: it is the ordinary dot product
$\sum_i a_i b_i$ when the data are a list of numbers, an integral
$\int_{\timeint_\smeas} a\,b\,dt$ when they are a time record, and
$\sum_{k=1}^{K} \int_{\body_\smeas} a_k b_k\,dV$ when they are images at
the instants $t_k$, or $\int_{\timeint_\smeas}\!\int_{\body_\smeas} a\,b\,dV\,dt$ when they
form a field in both space and time. The noise covariance
$\Sigma$ describes how uncertain each datum is, and multiplying by
$\Sigma^{-1}$ makes precise measurements count for more than noisy ones.
Two special cases show what $J$ is in practice. When the data are $N$
readings $y_i$ with independent noise of standard deviation $s_i$,
\begin{equation}\label{eq:objective_discrete}
  J = \frac12 \sum_{i=1}^{N}
      \frac{\bigl[(\obs u_\sobs)_i - y_i\bigr]^{2}}{s_i^{2}} + \reg(p),
\end{equation}
the familiar weighted least-squares misfit; if all readings are equally
precise, $s_i = s$, it is proportional to the mean squared error (MSE)
$\tfrac1N \sum_i [(\obs u_\sobs)_i - y_i]^{2}$ that serves as the loss in
most data-driven methods. When the data are a full field recorded over
the measured region with uniform, uncorrelated noise,
\begin{equation}\label{eq:objective_field}
  J = \frac{1}{2s^{2}} \int_{\timeint_\smeas}\!\int_{\body_\smeas}
      \bigl| \obs u_\sobs - y \bigr|^{2} \, dV\,dt + \reg(p),
\end{equation}
which, with the strain as observable, is the objective used to learn
the constitutive laws of an electrode particle from strain-field
images~\citep{ihuaenyi_learning_2025}.

The regularizer encodes prior knowledge about the parameters. A common
choice is $\reg(p) = \tfrac{\beta}{2}\|p - \bar p\|^{2}$, which pulls the
parameters toward a prior estimate $\bar p$ with regularization weight $\beta \geq 0$;
for a parameter that varies in space, $\tfrac{\beta}{2}\int |\nabla
p|^{2}\,dV$ penalizes roughness instead --- the same form as the
gradient-energy term of phase-field
models~\citep{singh_microstructure-chemomechanics_2024}, but encoding a
prior assumption about the parameter rather than a physical interfacial
energy. A regularizer adds no information from either the measurement or
the governing equations. In this it differs from the residual terms of a
physics-informed loss function~\citep{li_physics-guided_2021}, which
enforce the governing equations approximately, as penalties; here those
equations are imposed exactly, as the constraints
\eqref{eq:F}--\eqref{eq:G}. The regularizer only chooses among parameter
values that the data cannot tell apart, a point that becomes important in
Section~\ref{sec:identifiability}.

We assume throughout that the forward problem has a unique solution for
every admissible $p$; that $F$ and $G$ are continuously Fr\'echet
differentiable, meaning that a small change in the fields or parameters
produces a proportionally small and smoothly varying change in the
equations; and that $\partial F/\partial u_\shid$ is boundedly invertible,
meaning that the linearized balance law can be solved for the hidden
field, as a well-posed diffusion or heat-conduction problem can. No invertibility has been assumed of
$\partial G/\partial u_\sobs$: when and why it fails is part of what
Section~\ref{sec:coupling} answers.

\section{The adjoint method and solvability}\label{sec:adjoint}

\subsection{The adjoint system}\label{sec:lagrangian}

With multipliers $\lambda_\shid \in \adj{Z_\shid}$ and
$\lambda_\sobs \in \adj{Z_\sobs}$, define the Lagrangian
\begin{equation}\label{eq:lagrangian}
  \lag(u_\shid, u_\sobs, p, \lambda_\shid, \lambda_\sobs) = J
  + \bigl\langle \lambda_\shid, F(u_\shid,u_\sobs,p) \bigr\rangle
  + \bigl\langle \lambda_\sobs, G(u_\shid,u_\sobs,p) \bigr\rangle .
\end{equation}
Here an asterisk on a space denotes its dual: $\adj{Z}$ is the space of
quantities that pair with an element of $Z$ to give a scalar, through the
bracket $\langle\cdot,\cdot\rangle$. The pairing plays the role that work
plays in mechanics, between a force and a displacement, as the
virtual-work reading below makes explicit, and that the product of a
conjugate force and flux plays in thermodynamics. An asterisk on an
operator denotes its adjoint, defined by moving the operator from one
side of the bracket to the other,
$\langle A u, v\rangle = \langle u, \adj{A} v\rangle$ for all $u$ and $v$;
for a matrix with the ordinary dot product the adjoint is the transpose,
$\adj{A} = A^{T}$, and for a differential operator it follows from
integration by parts.
Each multiplier has the tensorial order of the
equation it enforces. In the chemo-mechanical problems of this paper,
$\lambda_\shid$ enforces a diffusion equation and is a scalar field,
while $\lambda_\sobs$ enforces mechanical equilibrium and is a vector
field, a virtual displacement; for a temperature observable
$\lambda_\sobs$ is a scalar, and for a stress observable it would be a
second-order tensor.
Stationarity with respect to the two
fields gives the linear system
\begin{equation}\label{eq:adj_system}
  \begin{bmatrix}
    \adj{\left(\dfrac{\partial F}{\partial u_\shid}\right)} &
    \adj{\left(\dfrac{\partial G}{\partial u_\shid}\right)} \\[10pt]
    \adj{\left(\dfrac{\partial F}{\partial u_\sobs}\right)} &
    \adj{\left(\dfrac{\partial G}{\partial u_\sobs}\right)}
  \end{bmatrix}
  \begin{bmatrix} \lambda_\shid \\[6pt] \lambda_\sobs \end{bmatrix}
  = -
  \begin{bmatrix} 0 \\[6pt] \dfrac{\partial J}{\partial u_\sobs}
  \end{bmatrix},
  \qquad
  -\pd{J}{u_\sobs} = -\adj{\obs}\Sigma^{-1}(\obs u_\sobs - y).
\end{equation}
The adjoint problem is driven by the measurement residual, carried back
from the data space by $\adj{\obs}$; where the specimen is unmeasured,
$\adj{\obs}$ returns zero. The zero in the first component expresses the
fact that the hidden field is never driven directly by the data, that is,
$\partial J/\partial u_\shid = 0$. Once the multipliers are known, the
gradient can be written as
\begin{equation}\label{eq:gradient}
  \frac{dJ}{dp}
  = \pd{J}{p}
  + \adj{\left(\pd{F}{p}\right)} \lambda_\shid
  + \adj{\left(\pd{G}{p}\right)} \lambda_\sobs .
\end{equation}
A parameter in the balance law~\eqref{eq:F} is therefore seen only
through $\lambda_\shid$, which is itself driven by
$\adj{(\partial G/\partial u_\shid)}\lambda_\sobs$: the coupling
derivative $\partial G/\partial u_\shid$ is the channel through which
the measurement informs the hidden field.

For mechanics the adjoint has a familiar meaning. When the coupling
relation is mechanical equilibrium, $G = \nabla\!\cdot\bm{\sigma}$ in
$\body$ with its boundary conditions, the term
$\langle \lambda_\sobs, G\rangle$ in \eqref{eq:lagrangian} becomes, after
integration by parts, $-\int_\body \symgrad\lambda_\sobs : \bm{\sigma}\,dV$
plus the work of the boundary tractions. It is the virtual work of the
stress on a virtual displacement $\lambda_\sobs$. The adjoint equation
selects, among all virtual displacements, the one whose virtual work
reproduces the sensitivity of the data misfit. The virtual fields method
of experimental mechanics rests on the same principle of virtual work,
with virtual fields chosen to isolate the parameters
sought~\citep{grediac_virtual_2006}; the adjoint constructs one such field
from the data residual, and it delivers the gradient with respect to all
parameters at once. The two methods thus share a root in the principle of
virtual work, but differ in what they require. The virtual fields method
evaluates the virtual work with the measured field itself and needs no
forward solution, which presupposes that the field entering the
constitutive law is measured throughout the body. The adjoint method
solves the forward problem instead, and so applies when that field is
hidden, as in the multiphysics problems considered here.

\subsection{One operator decides solvability}\label{sec:schur}

The coupled adjoint system \eqref{eq:adj_system} has a simple structure,
and it is worth unfolding step by step. Written out row by row, it reads
\begin{align}
  \adj{\Bigl(\pd{F}{u_\shid}\Bigr)}\lambda_\shid
    + \adj{\Bigl(\pd{G}{u_\shid}\Bigr)}\lambda_\sobs &= 0,
    \label{eq:adj_row_h}\\
  \adj{\Bigl(\pd{F}{u_\sobs}\Bigr)}\lambda_\shid
    + \adj{\Bigl(\pd{G}{u_\sobs}\Bigr)}\lambda_\sobs &= -\pd{J}{u_\sobs}.
    \label{eq:adj_row_o}
\end{align}
The two rows play different roles. The first has no source of its own:
the hidden adjoint $\lambda_\shid$ is determined by $\lambda_\sobs$,
through the coupling. Because the balance law $F=0$ is well posed, this
row can be solved for $\lambda_\shid$,
\begin{equation}\label{eq:lambda_h}
  \lambda_\shid = -\Bigl[\adj{\Bigl(\pd{F}{u_\shid}\Bigr)}\Bigr]^{-1}
                   \adj{\Bigl(\pd{G}{u_\shid}\Bigr)}\lambda_\sobs ,
\end{equation}
which is the response of the adjoint balance law to a source supplied by
$\lambda_\sobs$. Substituting \eqref{eq:lambda_h} into the second row
eliminates the hidden field and leaves a single equation for
$\lambda_\sobs$,
\begin{equation}\label{eq:schur}
  \adj{S}\,\lambda_\sobs = -\pd{J}{u_\sobs},
\end{equation}
in which $\adj{S}$ is the adjoint of the operator
\begin{equation}\label{eq:S_def}
  S = \pd{G}{u_\sobs}
      - \pd{G}{u_\shid}\Bigl(\pd{F}{u_\shid}\Bigr)^{-1}\pd{F}{u_\sobs} .
\end{equation}

Intuitively, $S$ is the linearized coupling seen from the observable
field once the hidden field has been accounted for. A small change
$\delta u_\sobs$ alters the coupling directly, by
$(\partial G/\partial u_\sobs)\,\delta u_\sobs$, which is the first term
of \eqref{eq:S_def}. In a two-way coupling it also disturbs the balance
law, by $(\partial F/\partial u_\sobs)\,\delta u_\sobs$; the hidden field
adjusts to restore the balance, by
$\delta u_\shid = -(\partial F/\partial u_\shid)^{-1}
(\partial F/\partial u_\sobs)\,\delta u_\sobs$, obtained by linearizing
$F = 0$; and that adjustment alters the coupling in turn, by
$(\partial G/\partial u_\shid)\,\delta u_\shid$. This feedback loop is the
second term. The direct effect and the loop together give
$S\,\delta u_\sobs$: by the chain rule, $S = \mathrm{d}G/\mathrm{d}u_\sobs$
is the total derivative of the coupling with the hidden field slaved to
the observable one through the balance law,
$\mathrm{d}u_\shid/\mathrm{d}u_\sobs =
-(\partial F/\partial u_\shid)^{-1}\partial F/\partial u_\sobs$.

In the language of finite elements, eliminating $\lambda_\shid$ through
\eqref{eq:lambda_h} is static condensation: the hidden field plays the
role of internal degrees of freedom condensed out of the system, and $S$
is the condensed operator, known as the Schur complement of the forward
Jacobian. Here we call it the \emph{reduced coupling Jacobian}. In a
one-way coupling problem, $\partial F/\partial u_\sobs = 0$, the feedback
loop is absent, and $S = \partial G/\partial u_\sobs$. Seen the other way
round, a two-way coupled adjoint problem is a one-way problem whose
coupling operator has been corrected by feedback through the hidden
field.

The elimination of the first row through
\eqref{eq:lambda_h} is exact, so the solvability of the
whole adjoint problem rests on the single equation \eqref{eq:schur}. It
has a unique solution exactly when $\adj{S}$ can be inverted, in the
stable sense that a small change in the residual $\obs u_\sobs - y$
produces a small change in $\lambda_\sobs$.
When can that fail? The adjoint system \eqref{eq:adj_system} uses the
same operator as the linearized forward problem, only transposed, and
transposition reverses the direction in which information travels: from
the measurement back toward the parameters, as in the lower row of
Figure~\ref{fig:chain}.
It can therefore be solved
whenever the linearized forward problem can, and it fails only where the
forward problem itself loses its unique solution. Mathematically, this
happens at a turning point, where a branch of solutions folds back on
itself, or at a bifurcation, where it splits. In a physical system such
points are instabilities: the buckling of a structure, the onset of
necking or of strain localization~\citep{hill_general_1958}, the runaway
of an exothermic reaction. Whether the adjoint can be solved is therefore
a physical question: which instability can the coupling exhibit?
Section~\ref{sec:coupling} answers it for four physical couplings.

\subsection{The backward sweep}\label{sec:oneway_adjoint}

The backward sweep is drawn as the lower row of Figure~\ref{fig:chain}:
$\lambda_\sobs$ is found first, from the measurement residual, through
\eqref{eq:schur}; and \eqref{eq:lambda_h} then returns $\lambda_\shid$.
When the coupling is one-way, \eqref{eq:oneway_cond}, $S$ reduces to
$\partial G/\partial u_\sobs$ and the sweep is two successive solves,
\begin{equation}\label{eq:oneway_adj}
  \adj{\left(\pd{G}{u_\sobs}\right)}\lambda_\sobs
    = -\adj{\obs}\Sigma^{-1}(\obs u_\sobs - y),
  \qquad
  \adj{\left(\pd{F}{u_\shid}\right)}\lambda_\shid
    = -\adj{\left(\pd{G}{u_\shid}\right)}\lambda_\sobs ,
\end{equation}
in the exact reverse of the forward chain \eqref{eq:chain}:
\begin{equation}\label{eq:chain_adjoint}
  \frac{dJ}{dp} \;\longleftarrow\; \lambda_\shid
  \;\;\Bigl(\text{via } \adj{\bigl(\partial F/\partial u_\shid\bigr)}\Bigr)
  \;\longleftarrow\; \lambda_\sobs
  \;\;\Bigl(\text{via } \adj{\bigl(\partial G/\partial u_\sobs\bigr)}\Bigr)
  \;\longleftarrow\; \text{residual}.
\end{equation}
Each arrow of \eqref{eq:chain_adjoint} is traversed by the adjoint of
the operator that generated the corresponding arrow of \eqref{eq:chain}.
This reversal is what allows the sensitivity with respect to all
parameters to be extracted from a single backward sweep, and it underlies
the adjoint training of differential-equation-based neural
networks~\citep{chen_neural_2018}.

\section{Solvability: four examples of physical couplings}\label{sec:coupling}

\begin{figure}[htbp]
  \centering
  \includegraphics[width=\textwidth]{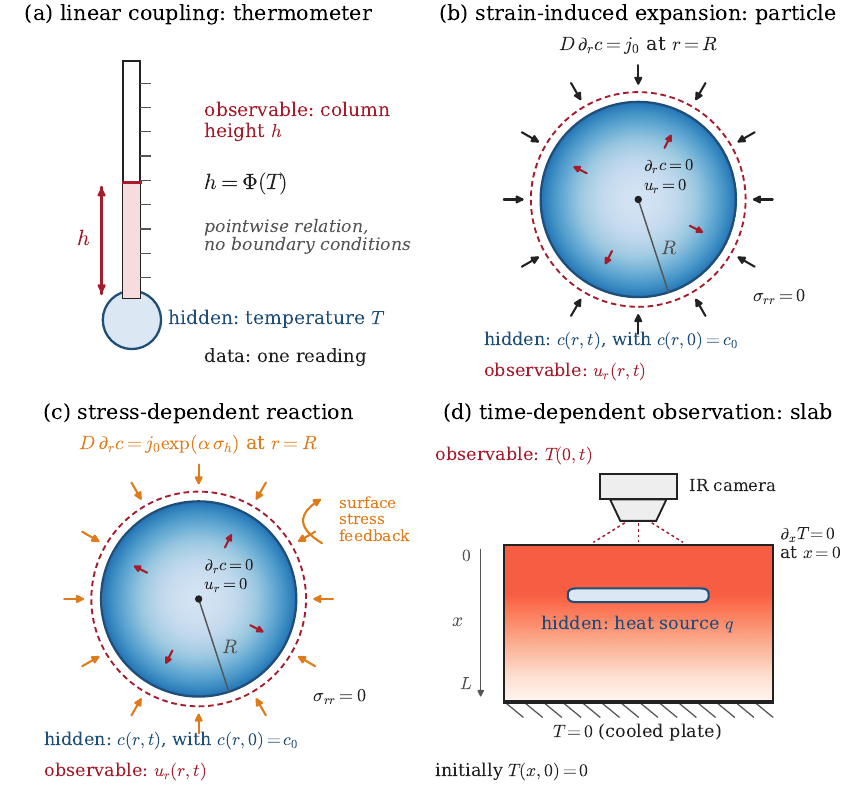}
  \caption{The four couplings of Section~\ref{sec:coupling}; blue marks
    the hidden field and red the observable. (a)~A thermometer: the
    column height $h$ is a pointwise function of the temperature $T$,
    recorded as one reading. (b)~An electrode particle of radius $R$ under
    a prescribed surface influx $j_0$, with symmetry at the centre, a
    traction-free surface and an initial concentration $c_0$; the hidden
    concentration $c(r,t)$ produces the radial displacement $u_r(r,t)$,
    and the dashed circle marks the expanded surface. (c)~The same
    particle with a surface reaction whose rate depends on the hydrostatic
    stress $\sigma_h$ at the surface, a feedback that acts only through
    the boundary. (d)~A slab of thickness $L$ with a buried heat source
    $q$, an adiabatic surface at $x = 0$ observed by an infrared camera, a
    cooled back face at $x = L$, and zero initial temperature.}
  \label{fig:examples}
\end{figure}

Section~\ref{sec:schur} reduced the solvability of the adjoint problem to
a single operator and related its failure to physical instability.
In this section, we use four examples of different coupling mechanisms to further clarify the structure of the operator $S$ as defined by \eqref{eq:S_def}.
We will show that the type of that operator and the adjoint method for the inverse problem follow the underlying physics behind the coupling.
The four examples are in order of increasing complexity.
For each we write the coupling relation $G$, read off its two
derivatives, and state what they imply for the adjoint. We will also discuss when it can fail,
how smooth it is, and how far information from the sensors reaches into
the body. Figure~\ref{fig:examples} sketches the four settings, with their
geometry and their boundary and initial conditions.

\subsection{Linear coupling: the thermometer}\label{sec:free}

The thermometer example in Table~\ref{tab:examples} relates column height to
temperature through thermal expansion. Similarly, a free bar of chemically-active materials relates axial strain
to concentration through the intercalation eigenstrain,
$\varepsilon = \eta c$, where $c$ is the concentration of the intercalated species (measured from a stress-free reference) and $\eta$ is the linear expansion coefficient per unit concentration; a photoelastic fringe order is proportional to
the principal stress difference. In each case the observable is an
explicit pointwise function of the hidden field,
\begin{equation}\label{eq:G_free}
  G = u_\sobs - \Phi(u_\shid) = 0,
  \qquad
  \pd{G}{u_\sobs}\ = I ,
  \qquad
  \pd{G}{u_\shid} = -\Phi'(u_\shid).
\end{equation}
Here, $I$ is the identity operator.
For this reason, the adjoint
equation \eqref{eq:schur} for the observable field needs no solve: its left-hand side is
$\lambda_\sobs$ itself, and $\lambda_\sobs$ is simply the weighted
residual carried back onto the field by $\adj{\obs}$,
\begin{equation}\label{eq:adj_free}
  \lambda_\sobs = -\adj{\obs}\Sigma^{-1}(\obs u_\sobs - y).
\end{equation}
It then enters the adjoint of the hidden field as the source
$\Phi'(u_\shid)\,\lambda_\sobs$, point by point.
Three interesting findings are as follows.

First, At an unmeasured point,
$\lambda_\sobs = 0$, so the hidden field there receives no information from the back-propagating adjoint process.
In other words, information is strictly local, and partial measurement means partial information, which is an intuitive finding.

Second, the derivative $\Phi'$ is the channel through which a measurement
informs the hidden field. And interestingly, physical laws can make it vanish. For example, the
thermal expansion coefficient of water passes through zero near
\qty{4}{\degreeCelsius}, so a water-filled thermometer is blind there;
the photo-elastic intensity varies as the square of the sine of the fringe
order and has zero slope at every fringe extreme. At such states the
adjoint exists and can well function to solve the inverse problem, yet carries no first-order
information about the hidden field.
In other words, solvability never fails for this class of linear coupling systems, but the information channel can close.
It is also the simplest instance of a
distinction to be developed in Section~\ref{sec:identifiability}: a solvable
adjoint is not the same as an informative one for identification.
When the relation is implicit, $G(u_\shid,u_\sobs) = 0$ with
$\partial G/\partial u_\sobs = a(x)\,I$, the observed field adjoint satisfies $a(x)\lambda_o=-\partial J/\partial u_o$. This equation is singular
exactly where $a$ vanishes, that is, where the implicit function
theorem fails and the observable is no longer guaranteed to be determined by the hidden
field.

Third, an isotropic eigenstrain $\eta c\,\Iden$ in a
three-dimensional body satisfies the compatibility conditions only when
$c$ is an affine function of position~\citep{timoshenko_theory_1970}.
In other words, free expansion is algebraic only if the eigenstrain is compatible.
Any other distribution forces the body to deform elastically to remain
continuous, internal stress develops, and the coupling is no longer
pointwise. That will be explored in the next case.

\subsection{Strain-induced expansion in a particle: elliptic coupling}\label{sec:constrained}

During intercalation~\citep{whittingham_intercalation_1982} the concentration in an electrode particle is usually
non-uniform, so the intercalation eigenstrain is incompatible and the
particle must deform mechanically. This deformation is usually elastic; constraint by a substrate or by
neighboring particles has the same effect~\citep{zhao_reactive_2012,zhao_concurrent_2012,pharr_kinetics_2012,lin_morphology-property_nodate}. The observable displacement
is then determined by mechanical equilibrium,
\begin{equation}\label{eq:G_mech}
  G = \nabla\!\cdot\Bigl[\Cten:\bigl(\symgrad u_\sobs
      - \eig(u_\shid)\bigr)\Bigr] = 0,
\end{equation}
so that
\begin{equation}\label{eq:G_mech_derivs}
  \pd{G}{u_\sobs} = \nabla\!\cdot\bigl(\Cten:\symgrad\,\cdot\,\bigr),
  \qquad
  \pd{G}{u_\shid} = -\nabla\!\cdot\bigl(\Cten:\eig{}'(u_\shid)\,\cdot\,\bigr),
\end{equation}
with the boundary conditions of the forward problem. The adjoint of the
observable field solves an elastostatic problem,
\begin{equation}\label{eq:adj_mech}
  \nabla\!\cdot\bigl(\Cten:\symgrad\lambda_\sobs\bigr)
  = \adj{\obs}\Sigma^{-1}(\obs u_\sobs - y),
\end{equation}
with the homogeneous version of the forward boundary conditions.

This expression has a direct physical meaning: \eqref{eq:adj_mech} is an
ordinary problem of elastostatics, and $\lambda_\sobs$ is the
displacement the body would undergo if the weighted measurement residual
were applied to it as a body force. Two interesting properties of the adjoint become clear,
and they answer the two questions that we asks of every coupling in the beginning of this section.
First, for a linear elastic material with positive-definite moduli, the adjoint has exactly one solution once the boundary conditions rule out rigid-body motion; this covers the particle of Section 7. For nonlinear or prestressed materials it can fail, and it fails exactly where the forward problem does: at a bifurcation of the deformed state, such as buckling, or, in the extreme case, where the material loses strong ellipticity and deformation localizes into a band — the point at which some plane wave through the material no longer has a real speed. These are properties of the material model and loading, not of the inverse problem. Second, the adjoint can reach the whole body. A point force
displaces every point of an elastic solid, by an amount that decays with
distance, for example, as $1/r$ in Kelvin's solution, so a residual recorded on
the surface reaches the interior. In other words, unmeasured regions still contribute to
the gradient, more weakly the farther they lie from the sensors.

As a worked example, consider a spherical electrode particle of radius
$R$ (Figure~\ref{fig:examples}b). The intercalation species (lithium ion here) enters through its surface at a
prescribed rate $j_0$ and diffuses inward according to Fick's law,
\begin{equation}\label{eq:ex1_F}
  \pd{c}{t} = \frac{1}{r^{2}}\pd{}{r}\!\left(r^{2} D\,\pd{c}{r}\right),
  \qquad
  D\,\pd{c}{r}\Big|_{r=R} = j_{0},
  \qquad
  \pd{c}{r}\Big|_{r=0} = 0 ,
\end{equation}
starting from a uniform concentration $c_0$. As it does so the particle
swells, and the radial displacement $u_r$ (the observable) follows
from the equilibrium equation \eqref{eq:G_mech} with the chemical
eigenstrain $\eig = \tfrac{\Omega}{3}(c - c_{0})\Iden$, the center held
fixed, $u_r(0) = 0$, and the surface free of traction,
$\sigma_{rr}(R) = 0$. The coupling is one-way and of the constrained type
just described, so the adjoint problem is well posed.

The measurement records $u_r(r,t)$, a radially symmetric quantity.
Section~\ref{sec:identifiability}, where we will discuss identifiability, shows that such a measurement cannot
detect anisotropy in the material: it sees only the isotropic part of
any coefficient tensor. We therefore identify two scalar parameters, the
partial molar volume $\Omega$ and the diffusivity $D$, written below in
nondimensional form as $\bar\Omega$ and $\bar D$.

Let $D_{\mathrm{ref}}$ and $\Omega_{\mathrm{ref}}$ denote fixed reference values
of the diffusivity and partial molar volume, chosen a priori (e.g., from
literature estimates). We introduce the nondimensional variables
\begin{equation*}
  \bar r = r/R,\quad \bar t = tD_{\mathrm{ref}}/R^{2},\quad
  c_{\mathrm{ref}} = j_{0}R/D_{\mathrm{ref}},\quad
  u_{\mathrm{ref}} = \Omega_{\mathrm{ref}}c_{\mathrm{ref}}R/3
\end{equation*}
which bring all quantities to order one; in the synthetic tests below,
$D_{\mathrm{ref}}$ and $\Omega_{\mathrm{ref}}$ are set to the true values, so
that the true nondimensional parameters equal unity.
This is a necessary step of solving multiphysical inverse problems, rather than a matter of taste.
In SI units, for a particle of radius \SI{1}{\micro\meter},
the objective and its gradient are of order $10^{-30}$, and a
quasi-Newton optimizer with default tolerances stops after a single
iteration, having registered no change.

The forward solver is verified against the analytical solution for a
sphere under constant influx, and the discrete adjoint against finite
differences, to the roundoff floor (\ref{app:discrete}). With $2\%$
observation noise and a starting guess off by $50\%$ in $\bar\Omega$ and
$200\%$ in $\bar D$, the inversion recovers $\bar\Omega$ to $0.005\%$ and
$\bar D$ to $0.70\%$ in $23$ objective evaluations
(Figure~\ref{fig:ex1}a). Over $20$ independent noise realizations the
scatter is $\sigma(\bar\Omega) = 5.6\times10^{-4}$ and
$\sigma(\bar D) = 6.0\times10^{-3}$.

The tenfold difference between the two is physical. Mass balance makes
the amount of lithium intercalated independent of the diffusivity, so
$\bar\Omega$ scales the displacement amplitude directly, while $\bar D$
is visible only through the curvature of the concentration profile. The
same asymmetry appears in the optimizer, where $\bar\Omega$ converges in
three evaluations and $\bar D$ in eighteen.

\subsection{Stress-dependent reaction: feedback through the boundary}
\label{sec:arrhenius}

Reaction rates at the surface of an intercalation electrode depend on
stress, because mechanical work enters the activation energy of the
reaction. A common form makes the surface flux depend exponentially on
the hydrostatic stress there~\citep{cogswell_coherency_2012,
lin_morphology-property_nodate},
\begin{equation}\label{eq:arrhenius}
  D\,\pd{c}{r}\Big|_{\partial\body} = j_0 \exp\bigl(\alpha\,\sigma_h\bigr),
\end{equation}
where the coefficient $\alpha$ measures how strongly the stress speeds
up or slows down the reaction. The hidden concentration is now the
accumulation of a stress-dependent rate, and the balance
law~\eqref{eq:F} depends on the observable displacement through
$\sigma_h$. Note that the Fickian diffusion process in the previous example still exists and drives the diffusion-induced stress.
Hence, the coupling is two-way, but only through the boundary
condition (Figure~\ref{fig:examples}c).

That restriction keeps the feedback simple. At each instant the reaction
obtains the mechanical information through a single number, which is the surface stress, so the
feedback loop of Section~\ref{sec:schur} is one loop rather than a field
of them.
The displacement enters the balance law only through the surface stress,
$\delta\sigma_h = w^{T}\delta u_\mathrm{o}$, where $w$ reads the surface stress out of a displacement field, so that
$\partial F/\partial u_\mathrm{o} = -q'\, e_B\, w^{T}$, a matrix of rank
one. Here $q' = \mathrm{d}q/\mathrm{d}\sigma_h = \alpha j_0
e^{\alpha\sigma_h}$ is the sensitivity of the surface flux to the
surface stress, and $e_B$ is the vector that injects a unit flux into
the outermost cell, nonzero only in the boundary row of the discretized
diffusion equation. Substituting into~\eqref{eq:S_def} gives
\begin{equation}
S = A - z\, w^{T}, \qquad
z = -q'\,\frac{\partial G}{\partial u_\mathrm{h}}
    \Big(\frac{\partial F}{\partial u_\mathrm{h}}\Big)^{-1} e_B,\label{eq:schur_rank1}
\end{equation}
where $A = \partial G/\partial u_\mathrm{o}$ is the elastic operator of
Section~\ref{sec:constrained}, and $z$ is the mechanical load that the
concentration change caused by a unit increase in surface flux exerts
on the particle, scaled by $q'$. Computing $z$ costs one diffusion solve. Whether this one correction can make $S$ singular and the adjoint problem unsolvable is
decided by the Sherman--Morrison formula for a matrix
plus a single such term,
\begin{equation}\label{eq:sm}
  S \text{ is singular} \iff 1 - w^{T}A^{-1}z = 0,
\end{equation}
and evaluating it costs one additional elastic solve. The exponential
in~\eqref{eq:arrhenius} changes the size of the correction with the
stress, but not the type of the problem: the adjoint, $S^{*}\lambda_\mathrm{o} = A^{T}\lambda_\mathrm{o}
- w\,(z^{T}\lambda_\mathrm{o})$, remains the elastic problem of
Section~\ref{sec:constrained} with one additional load at the surface,
whose magnitude is the single number $z^{T}\lambda_\mathrm{o}$.

Exponential feedback is the classical source of exactly this kind of
singularity. In the theory of thermal explosion, an Arrhenius heat
source balanced by conduction has a steady state only below a critical
strength of the source; at that strength the branch of solutions turns
back on itself, and the linearized problem becomes
singular~\citep{frank-kamenetskii_diffusion_1955, barenblatt_thermal_1998}.
A stress-dependent surface reaction has the same structure. When the
feedback is destabilizing --- when the stress that the reaction produces
accelerates the reaction --- the forward problem can reach such a turning
point, and by the argument of Section~\ref{sec:schur} the adjoint becomes
singular there and nowhere else.

The elimination behind $S$ also has a familiar counterpart in battery
mechanics. Eliminating the displacement from the surface stress, the same
condensation as in Section~\ref{sec:schur} but applied to the
mechanical block, expresses $\sigma_h$ through the concentration
alone, and for a spherical particle the result is the
well-known formula
$\sigma_h(r) = \tfrac{2\Omega E}{9(1-\nu)}\bigl[\langle c\rangle -
c(r)\bigr]$~\citep{cheng_evolution_2009}, which is thus, in the language of this
paper, a Schur complement.

As a worked example, the particle of Section~\ref{sec:constrained} keeps
its mechanics, and its surface influx is made stress-dependent as
in~\eqref{eq:arrhenius},
\begin{equation}\label{eq:ex2_F}
  D\,\pd{c}{r}\Big|_{r=1} = \exp\bigl(\alpha\,\sigma_h(1,t)\bigr),
  \qquad
  \sigma_h = K\bigl(\varepsilon_{kk} - \Omega c\bigr),
  \qquad
  \varepsilon_{kk} = \pd{u_r}{r} + \frac{2u_r}{r},
\end{equation}
with $K$ the bulk modulus and $\alpha$ a third parameter to be
identified. The forward solver reproduces the classical formula for
$\sigma_h$, and the two-way discrete adjoint passes the Taylor test
(\ref{app:discrete}).

The fold can be seen exactly in the discretized problem. At each
implicit time step, eliminating the bulk fields leaves a single equation
for the surface stress, $\sigma_h = a + b\,e^{\alpha\sigma_h}$, with $a$
and $b$ set by the state at the previous step. With
$\xi = \alpha(\sigma_h - a)$ it becomes $\xi = \delta\,e^{\xi}$,
$\delta = \alpha b\,e^{\alpha a}$ --- the equation of Semenov's lumped
theory of thermal explosion~\citep{frank-kamenetskii_diffusion_1955},
which has a solution only for $\delta \leq 1/e$. For this step the
singularity test~\eqref{eq:sm} evaluates to $1 - \xi$, which vanishes at
the same point, $\delta = 1/e$: a time step loses its solution exactly
where the adjoint becomes singular.

\begin{figure}[htbp]
  \centering
  \includegraphics[width=\textwidth]{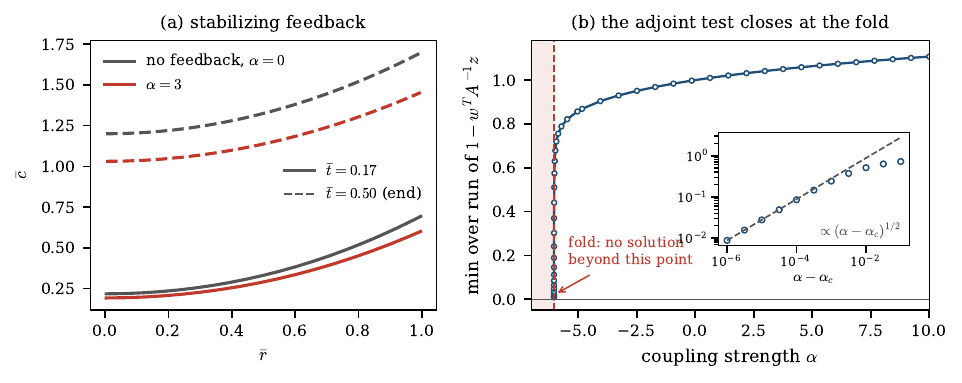}
  \caption{The stress-dependent reaction. (a)~Concentration profiles with and without the stress-dependent flux,
early in the run (solid) and at its end (dashed);compressive surface stress
    suppresses intercalation when the feedback is stabilizing. (b) The
singularity test~\eqref{eq:sm}, taken as its minimum over the run,
against coupling strength. It vanishes at the critical coupling
$\alpha_c = -6.04$ (dashed), beyond which the forward problem has no
solution. Inset: the same test near the fold, on logarithmic axes
against $\alpha - \alpha_c$; it vanishes as $(\alpha - \alpha_c)^{1/2}$.}
  \label{fig:ex2_feedback}
\end{figure}

Figure~\ref{fig:ex2_feedback} shows the consequence. The physically
expected sign is $\alpha > 0$: Butler--Volmer kinetics with a positive
activation volume make compression slow down insertion. The surface is
then in compression during intercalation, the exponential factor is
below unity, and the feedback is stabilizing: less lithium enters
(panel a), the surface displacement at $\alpha = 3$
it reduced by $14.5\%$ (panel a), and the
test~\eqref{eq:sm} never falls below unity, so the adjoint is never singular. A singularity requires the opposite sign,
which we impose to illustrate it. For $\alpha < 0$ the same
compression accelerates the influx and the feedback is destabilizing.
The test, taken as its minimum over the whole run, then falls steadily
and vanishes at $\alpha_c = -5.926$; for any stronger coupling some time
step has no solution at all (panel b). As the critical coupling is
approached the test vanishes as the square root of $\alpha - \alpha_c$
(inset of panel b), the signature of a fold. The singular adjoint is therefore
not a numerical accident. It marks the point at which stress-driven
intercalation runs away, if the coupling had the destabilizing sign.
For the stress-dependent reaction the destabilizing sign is
hypothetical, but the structure is not: in the thermal runaway of a
battery cell, an Arrhenius heat source accelerates the reaction that
produces it, and the same fold, with the same singular adjoint, is
physically reachable.

\subsection{Time-dependent observation: parabolic coupling}
\label{sec:timedep}

In the preceding cases the observable responds at once to the hidden
field. When it has dynamics of its own, the coupling relation is an
evolution equation. The infrared thermography of
Table~\ref{tab:examples} is the example (Figure~\ref{fig:examples}d):
the surface temperature is recorded while a reaction or intercalation
process releases heat at a rate $q(u_\shid)$, so
\begin{equation}\label{eq:G_heat}
  G = \rho c_p\,\pd{T}{t} - \nabla\!\cdot(k\nabla T) - q(u_\shid) = 0,
  \qquad
  \pd{G}{u_\sobs} = \rho c_p\,\partial_t - \nabla\!\cdot(k\nabla\,\cdot\,).
\end{equation}
The adjoint is a heat equation run backward in time,
\begin{equation}\label{eq:adj_heat}
  -\rho c_p\,\pd{\lambda_\sobs}{t} - \nabla\!\cdot(k\nabla\lambda_\sobs)
  = -\adj{\obs}\Sigma^{-1}(\obs T - y),
  \qquad
  \lambda_\sobs(\cdot,T) = 0 .
\end{equation}
It starts at the end of the observation window, where $\lambda_\sobs$
vanishes because no data lie beyond it, and is integrated toward the
start.

Both questions of this section have clear answers here. The adjoint is
always solvable: run backward in time, it is an ordinary linear
heat-conduction problem, and linear conduction has no instability. Its
reach is limited in two ways, both set by the physics of conduction. In
time it is \emph{causal in reverse}: its value at time $t$ collects
residuals only from later times, so heat released late in the window is
informed by little data. In space, diffusion acts as a \emph{low-pass
filter}: a pattern of heat sources with spacing $\ell$ reaches the
surface attenuated by roughly $\exp(-4\pi^{2}\kappa t/\ell^{2})$, with
$\kappa = k/\rho c_p$, so infrared observation resolves heat sources only
on scales comparable to the diffusion length $\sqrt{\kappa t}$ or larger.
Fine-scale sources are hidden not by noise but by conduction.

\begin{figure}[htbp]
  \centering
  \includegraphics[width=\textwidth]{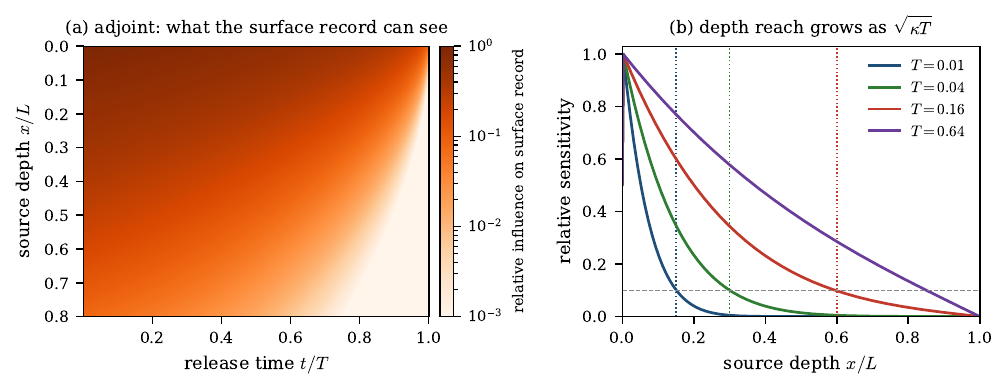}
  \caption{Time-dependent observation of a slab with an internal heat
    source, recorded at its adiabatic surface. (a)~The adjoint of the
    surface record: the relative influence of a unit source released at
    depth $x$ and time $t$ on the recorded signal, for a window
    $T = 0.16\,L^{2}/\kappa$, on a logarithmic scale. Sources deep in the
    slab or late in the window barely register. (b)~Sensitivity to a
    steady source against depth for four windows. Dotted lines mark
    $1.50\sqrt{\kappa T}$, where each curve falls to $10\%$ of its
    maximum; the longest window is limited by the cooled back face.}
  \label{fig:heat}
\end{figure}

A slab of thickness $L$ makes these limits concrete
(Figure~\ref{fig:heat}). A heat source acts inside it; the surface is
adiabatic and observed by an infrared camera over the window $(0,T)$, and
the back face rests on a cooled plate. The adjoint of the surface record
gives the influence of a unit source released at depth $x$ and time $t$
on the recorded signal. A source released late in the window has little
time to reach the surface: at depth $0.2L$, a source released after a
tenth of the window counts eleven times more than the same source
released after nine tenths of it. And the depth the record can see grows
with the window as the diffusion length: the sensitivity to a steady
source falls to $10\%$ of its maximum at a depth of $1.50\sqrt{\kappa T}$,
the same multiple for every window short enough not to feel the back
face. A short window sees only a thin surface layer, however fine the
camera.

\subsection{Summary: where the adjoint fails}\label{sec:coupling_summary}

Table~\ref{tab:coupling} collects the four couplings, and they share one
conclusion: the adjoint fails only where the forward problem itself loses
its unique solution, so the question of solvability is a question about
physical instability. The linear coupling fails only if the instrument
stops determining its reading; the elastic coupling only if the material
localizes; the stress-dependent reaction at the fold where intercalation
runs away; and linear conduction never. Solvability is therefore rarely
the obstacle to learning a parameter. What differs sharply between the
couplings is how far information travels. The linear coupling is the
only one in which an unmeasured region contributes nothing, while the
elastic and conductive couplings spread information through the body ---
the conductive one only to a depth of order $\sqrt{\kappa T}$. Whether
that information reaches a given parameter is the subject of
Section~\ref{sec:identifiability}.

\begin{table}[htbp]
  \centering
  \renewcommand{\baselinestretch}{1.0}\footnotesize
  \setlength{\tabcolsep}{3.5pt}
  \renewcommand{\arraystretch}{1.15}
  \caption{Four couplings and the adjoint problems they produce.}
  \label{tab:coupling}
  \begin{tabularx}{\textwidth}{@{}L{0.86} L{1.04} L{0.80} L{1.08} L{1.10} L{1.12}@{}}
    \toprule
    Coupling & Example & $\partial G/\partial u_\sobs$
      & Adjoint problem & Fails when & Information reach \\
    \midrule
    Linear & thermometer, free bar & identity
      & pointwise, no solve
      & only if the reading is no longer determined
      & local only \\[3pt]
    Diffusion-induced expansion & electrode particle & elliptic
      & elastostatics loaded by the residual
      & loss of strong ellipticity (localization)
      & global, decaying from sensors \\[3pt]
    Stress-dependent reaction & surface reaction under stress
      & elliptic $+$ one term & as above, with one boundary correction
      & fold of the forward solution (runaway)
      & global \\[3pt]
    Time-dependent observation & infrared thermography & parabolic
      & backward heat equation & never
      & causal in time, to depth $\sim\sqrt{\kappa T}$ \\
    \bottomrule
  \end{tabularx}
\end{table}

One kind of coupling is left out of this section. If the constitutive
relation involves gradients of the observable field --- a flux driven by
the gradients of both fields, for instance --- then
$\partial G/\partial u_\sobs$ is a first-order operator, and the adjoint
becomes a transport problem that carries information along the
streamlines of a drift set by the forward fields. Such problems are well
posed only under conditions on that drift and on where the boundary data
enter~\citep{bardos_problemes_1970}, extended to non-smooth drift
by~\citet{diperna_ordinary_1989}. And because the drift is typically
proportional to the gradient of the hidden field, its streamlines end at
critical points of that field, such as the centre of a symmetric
particle. We do not pursue this case here.

\section{Identifiability: what the adjoint can see}\label{sec:identifiability}

Section~\ref{sec:coupling} asked whether the adjoint problem can be
solved. This section asks what its solution can see. A parameter can be
learned or identified only if changing it changes what the instrument
records, and the adjoint gradient~\eqref{eq:gradient} measures exactly
that change. Let $\delta p$ be a small change of the parameters and
$\delta u_\sobs$ the change it produces in the observable field. Setting
the regularizer aside, the adjoint construction gives
\begin{equation}\label{eq:visibility}
  \Bigl\langle \frac{dJ}{dp},\,\delta p \Bigr\rangle
  = \bigl\langle \Sigma^{-1}(\obs u_\sobs - y),\;
    \obs\,\delta u_\sobs \bigr\rangle_Y .
\end{equation}
The left side is the change in the misfit that an optimizer sees when it
tries the step $\delta p$; the right side pairs the current residual with
the change that the step makes in the recorded data. If the right side
vanishes for every possible residual, then $\obs\,\delta u_\sobs = 0$, and
the change in parameter does not alter the prediction of the measurement.
In such a case, $\delta p$ is \emph{invisible} to the experiment: no
algorithm, objective function, or reduction of noise can distinguish $p$
from $p + \epsilon\,\delta p$ for small $\epsilon$ at first order in $\epsilon$. The water thermometer
near \qty{4}{\degreeCelsius} mentioned in Section~\ref{sec:free} is the
simplest case: a small change of temperature there does not expand the
column. Invisibility is therefore a property of the physical nature and
the measurement of the experiment as a whole, rather than a property of
the optimizer. The rest of this section analyzes the identifiability
from the structure of the gradient.

\subsection{What the gradient is made of}\label{sec:rankone}

Material coefficients enter the governing equations of chemo-mechanics
in two ways: a diffusivity multiplies the concentration gradient in
Fick's flux, and a partial molar volume converts concentration into
eigenstrain. For a uniform diffusivity tensor $\Dten$ in the balance law
of the hidden concentration, $\partial c/\partial t =
\nabla\!\cdot(\Dten\nabla c)$, with $\lambda_\shid$ its adjoint,
\begin{equation}\label{eq:grad_flux}
  \frac{dJ}{d\Dten}
  = \int_{\timeint}\!\int_{\body}
    \mathrm{sym}\bigl(\nabla\lambda_\shid \otimes \nabla c\bigr)
    \;dV\,dt .
\end{equation}
The same form holds for any coefficient that multiplies a gradient in a
flux law, such as the thermal conductivity in Fourier's law, with the
temperature in place of $c$. For the chemical eigenstrain
$\eig = \Oten\,\Delta c$, with $\Delta c = c - c_0$ the change of
concentration from the stress-free state, $\Oten$ uniform and the
displacement prescribed on the boundary,
\begin{equation}\label{eq:grad_eig}
  \frac{dJ}{d\Oten}
  = -\int_{\timeint}\!\int_{\body}
    \Cten : \mathrm{sym}\bigl(\lambda_\sobs \otimes \nabla c\bigr)
    \;dV\,dt ,
\end{equation}
and similarly for other eigenstrains, such as thermal expansion, with
the temperature in place of $c$. For a free face whose normal is parallel to $\nabla c$, the boundary term involves the same traction components, so the same conclusion holds; for other free faces the boundary term must be retained.

Both \eqref{eq:grad_flux} and \eqref{eq:grad_eig} follow from the step
behind every adjoint result of Section~\ref{sec:adjoint}: differentiate
the term in which the coefficient appears, and move the derivative onto
the adjoint field by integration by parts. Where tractions rather than
displacements are prescribed, \eqref{eq:grad_eig} gains a term on that
part of the boundary,
$\int\!\!\int c\,\Cten:\mathrm{sym}(\lambda_\sobs\otimes\nvec)\,dA\,dt$,
so a free surface carries information of its own, through its normal.

Interestingly, the two formulas share one structure, of measurement and
physics. At each point and instant, the gradient is built from the
tensor product of two vectors, $\mathbf{a}\otimes\mathbf{b}$, familiar
from continuum mechanics. The first vector comes from the adjoint field, namely $\nabla\lambda_\shid$
in $dJ/d\Dten$ and $\lambda_\sobs$ in $dJ/d\Oten$, and encodes the
sensitivity demanded by the measurement. The second is the
gradient of the field that the tensor multiplies, here the concentration
gradient $\nabla c$, and carries what the physics provides. A tensor
product of two vectors has only one pair of directions in it, so each
point of the body informs the tensor along one direction only, and the
full tensor can be learned only if these directions vary enough over the
body and over the course of the experiment. For a scalar coefficient,
such as an isotropic diffusivity, the tensor product reduces to the dot
product $\nabla\lambda_\shid\cdot\nabla c$, and the question becomes one
of magnitude rather than direction.

\begin{figure}[htbp]
  \centering
  \includegraphics[width=0.9\textwidth]{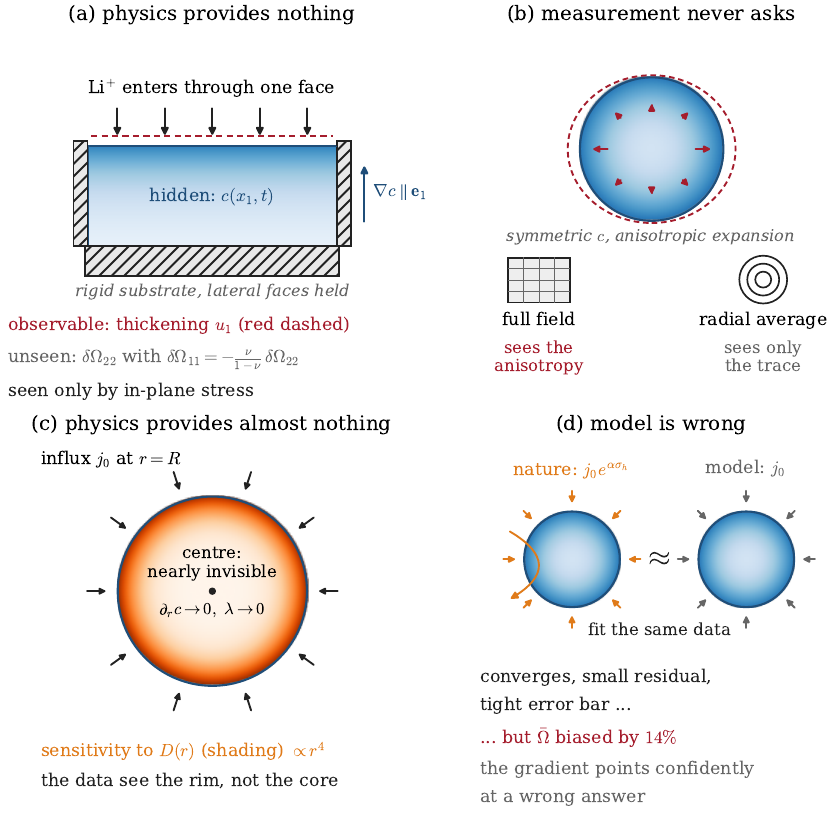}
  \caption{The four ways an experiment fails to learn a parameter
    (schematic); blue marks the hidden field, red the observable, orange
    the sensitivity or the feedback. (a)~One-face lithiation of a film
    held laterally on a rigid substrate: a transverse expansion
    compensated through Poisson's ratio changes no displacement
    (Section~\ref{sec:forward_null}). (b)~A symmetric particle with an
    anisotropic expansion: a full-field measurement sees the anisotropy,
    a radially averaged one only the trace (Section~\ref{sec:obs_null}).
    (c)~The sensitivity to a distributed diffusivity, falling as $r^{4}$
    toward the centre (Section~\ref{sec:resolution}). (d)~Data with a
    stress-dependent influx fitted by a model with a constant one: a
    converged, confident fit with a biased partial molar volume
    (Section~\ref{sec:model_error}).}
  \label{fig:scenarios}
\end{figure}

These formulas give identifiability a physical reading. As the opening
of this section showed, a change of the parameters is invisible when the
gradient along it vanishes whatever the data, that is, for every
possible residual. By \eqref{eq:grad_flux} and \eqref{eq:grad_eig}, this
happens when the tensor product, accumulated over the body and the
experiment, has no component along that change: $\nabla c$ vector
vanishes, or the directions it contains never cover the change. The
parameter then cannot be learned, even though the inverse problem is
solvable.We identify four scenarios in which a parameter cannot be learned: three
in which the product vanishes or nearly vanishes, and one in which it is
present but misleading. The following subsections treat each in turn. The physics may provide nothing along
some directions, when the forward gradient points in too few of them
(Section~\ref{sec:forward_null}); the measurement may never ask about
them, when the adjoint field points in too few of them for every
possible residual (Section~\ref{sec:obs_null}); the physics may provide
almost nothing, where the forward gradient becomes small without
vanishing (Section~\ref{sec:resolution}); and the model itself may be
wrong, so that the gradient points confidently toward a wrong answer
(Section~\ref{sec:model_error}). Figure~\ref{fig:scenarios} sketches the
four, with their configurations and boundary conditions.

\subsection{Failure example I: one-face diffusion, where the physics provides nothing}
\label{sec:forward_null}

Suppose a species diffuses into a thin body through a single face, as lithium does into a thin-film electrode, so that the concentration varies only through the thickness. Suppose also that the body cannot deform in its plane, because it is bonded to a rigid substrate or its lateral faces are held fixed (Figure~\ref{fig:scenarios}a).
Suppose also that the body is bonded to a rigid substrate and its lateral faces are constrained against in-plane motion, while the face through which lithium enters is free of traction (Figure 5a).The
concentration then varies along one direction only,
$\nabla c = c'(x_1)\,\mathbf{e}_1$, and \eqref{eq:grad_eig} contracts
$\delta\Oten$ with $\mathrm{sym}(\lambda_\sobs\otimes\mathbf{e}_1)$: any
$\delta\Oten$ whose eigenstress $\Cten:\delta\Oten$ has no component on
planes normal to $\mathbf{e}_1$ gives zero gradient for every $\lambda_\sobs$,
that is, whatever the measurement asks.

\begin{figure}[htbp]
  \centering
  \includegraphics[width=\textwidth]{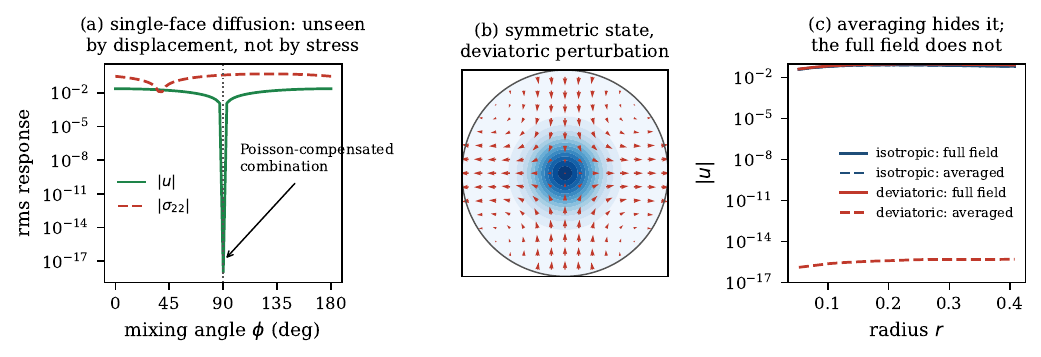}
  \caption{The two blind spots, computed in plane strain.
(a)~A film on a rigid substrate, clamped on the substrate face,
traction-free on the face through which lithium enters, and on rollers on
its lateral faces, with a concentration varying through the thickness only.
The vertical axis shows the root-mean-square over the body of the
displacement magnitude $|\mathbf u|$ (solid) and of the in-plane stress
$\sigma_{22}$ (dashed). The eigenstrain perturbation follows the path
$\delta\boldsymbol\Omega(\phi) = \cos\phi\,\mathbf A + \sin\phi\,\mathbf B$
with mixing angle $\phi$, where $\mathbf A = \operatorname{diag}(1,-1)/\sqrt2$
is deviatoric and $\mathbf B$ is the normalized Poisson-compensated
combination~\eqref{eq:poisson_null}. At $\phi = 90^\circ$ the displacement falls to
round-off while the stress does not; the dip of $\sigma_{22}$ near
$\phi \approx 38^\circ$ is where $\delta\Omega_{22} = 0$, and the
displacement there is unaffected.
(b)~A free circular particle, traction-free on its whole boundary, with a
radially symmetric concentration (shading) perturbed by a deviatoric
eigenstrain: the displacement (arrows) is not radially symmetric.
(c)~For the same particle, the displacement magnitude over rings of radius
$r$ (solid) and the ring average of its radial component (dashed), for an
isotropic and a deviatoric eigenstrain. The deviatoric response is of the
same order as the isotropic one when measured in full, but vanishes to
round-off when radially averaged.}
  \label{fig:nulls}
\end{figure}

The physical reason is simple. An eigenstrain acts on a body only through
the stress it would cause if the body could not deform, the eigenstress
$-\Delta c\,\Cten:\Oten$. Where the concentration varies along $\mathbf{e}_1$
alone, only the part of that eigenstress acting on planes normal to
$\mathbf{e}_1$ --- the traction it would exert across them, with
components $\sigma^{\mathrm{ch}}_{11}$, $\sigma^{\mathrm{ch}}_{21}$ and
$\sigma^{\mathrm{ch}}_{31}$ --- pushes the material; the rest is balanced
within each layer and moves nothing. A change $\delta\Oten$ of the
expansion tensor therefore produces no displacement at all if it leaves
these three traction components unchanged. For an isotropic elastic
material with Poisson's ratio $\nu$, that is the case exactly when
\begin{equation}\label{eq:poisson_null}
  \delta\Omega_{12} = \delta\Omega_{13} = 0,
  \qquad
  (1-\nu)\,\delta\Omega_{11}
    + \nu\,\bigl(\delta\Omega_{22} + \delta\Omega_{33}\bigr) = 0 .
\end{equation}
The second condition has a simple explanation. An extra expansion across the
layers, $\delta\Omega_{22}$ or $\delta\Omega_{33}$, is prevented by the
neighbouring material, and through the Poisson effect it pushes along
$\mathbf{e}_1$; reducing the expansion along $\mathbf{e}_1$ by the factor
$\nu/(1-\nu)$ cancels that push exactly. The body cannot tell the two
expansion tensors apart. Three combinations of the six components of
$\Oten$ are lost in this way --- the transverse expansions
$\delta\Omega_{22}$ and $\delta\Omega_{33}$, each with $\delta\Omega_{11}$
adjusted, and the transverse shear $\delta\Omega_{23}$ --- so half of the
tensor is invisible to a displacement measurement, however complete. In
plane strain a single combination is lost, $\delta\Omega_{22} = 1$ with
$\delta\Omega_{11} = -\nu/(1-\nu)$. Figure~\ref{fig:nulls}(a) confirms this
on a plane-strain computation:
along a path in eigenstrain space the displacement is of order $10^{-2}$
everywhere except at the Poisson-compensated combination, where it falls round-off.

A free surface does not necessarily help. The face through which the
species enters has its normal along $\mathbf{e}_1$, parallel to the
concentration gradient, so the surface term of Section~\ref{sec:rankone}
involves the same three traction components and the null survives, as Figure~\ref{fig:nulls}(a) shows for a film whose entry face is free of traction. Only
free faces with a different normal, such as the lateral edges of a film,
break it, and the information then comes from those edges alone.

Invisible to displacement, however, does not mean invisible to every
measurement. With no displacement, the total strain is zero, the elastic
strain is minus the eigenstrain, and the stress produced by the hidden
combination is the eigenstress itself, $-\Delta c\,\Cten:\delta\Oten$. Its components on planes
normal to $\mathbf{e}_1$ vanish by construction, but the in-plane
components do not: for an equal transverse expansion,
$\delta\Omega_{22} = \delta\Omega_{33} = 1$, the in-plane stress is
$-\Delta c\,E/(1-\nu)$, set by the biaxial modulus. In the computation of
Figure~\ref{fig:nulls}(a), the hidden combination moves the body by
$5\times10^{-19}$ yet produces an in-plane stress of $0.38$, comparable to its values elsewhere on the path. That in-plane stress, integrated
through the film thickness, is exactly what a substrate-curvature
measurement records, through Stoney's relation between film stress and
curvature~\citep{stoney_tension_1909, freund_thin_2004}, and such
measurements are routine for thin-film
electrodes~\citep{sethuraman_situ_2010}. The blind spot therefore belongs
to the pairing of loading and measurement. Under one-face diffusion, a
displacement measurement --- however complete --- cannot determine the
full expansion tensor, while a measurement of in-plane stress sees part
of what it misses. Recovering the tensor from displacements alone
requires concentration gradients in more than one direction: diffusion
through more than one face, or from an oblique direction.

\subsection{Failure example II: symmetric measurement, where the measurement never asks}
\label{sec:obs_null}

The other factor of the tensor product in~\eqref{eq:grad_eig} is the
adjoint field, and it is shaped by what is measured: the residual is
carried back onto the body by the adjoint of the observation operator,
$\adj{\obs}$, and loads it like a body force
(Section~\ref{sec:lagrangian}). Consider a particle whose concentration
is radially symmetric, $c = c(r)$, and a measurement that records only
radially symmetric quantities (Figure~\ref{fig:scenarios}b): a change in
radius or volume, as in dilatometry~\citep{hahn_dilatometric_2006} or in tracking the size of a
particle, or a radial profile reconstructed under an assumption of
symmetry. The worked example of Section~\ref{sec:constrained}, which
records $u_r(r,t)$, is of this kind.

A symmetric measurement can only produce a symmetric residual, and in an
isotropic, symmetric body a symmetric residual loads the material
radially, so the adjoint field it generates is radial too,
$\lambda_\sobs = \lambda(r)\,\nvec$, with $\nvec$ the radial direction.
The concentration gradient is radial as well, $\nabla c = c'(r)\,\nvec$.
At every point the two vectors of the tensor product therefore point
along the same direction, and~\eqref{eq:grad_eig} becomes
\begin{equation}\label{eq:grad_sym}
  \frac{dJ}{d\Oten}
  = -\int_{\timeint}\!\int_{\body}
    \lambda(r)\,c'(r)\;\Cten:(\nvec\otimes\nvec)\;dV\,dt .
\end{equation}
In a symmetric body every direction $\nvec$ occurs equally often, so the
tensor product $\nvec\otimes\nvec$ averages to the isotropic tensor $\Iden/d$, with
$d$ the number of dimensions, and for an isotropic material $\Cten:\Iden$
is again proportional to $\Iden$. For the free surface of a particle, the surface term of Section~\ref{sec:rankone} must be added; it has the same form, with the outward normal in
place of $\nvec$. The gradient is therefore proportional to the identity,
whatever the residual: a symmetric measurement learns only the trace of
$\Oten$, the volume change per unit concentration, and nothing about its
deviatoric part, which describes how the expansion differs between
directions.

It is tempting to read this as a statement about symmetric states, and
that reading is wrong. A deviatoric change of the expansion tensor,
imposed on the same symmetric concentration, does produce a displacement
--- the particle elongates along one direction and contracts along the
other (Figure~\ref{fig:nulls}b) --- and a full-field measurement sees it.
In the computation of Figure~\ref{fig:nulls}(c), its root-mean-square
magnitude is $8.7\times10^{-2}$, against $7.2\times10^{-2}$ for an
isotropic change of the same size. Only after radial averaging does it
vanish, to below $1\times10^{-15}$ at every radius: the elongation along
one direction and the contraction along the other cancel in the average.
\emph{Symmetry of the fields does not hide anisotropy; symmetry of the
measurement does.}

The practical consequence is direct. Chemical expansion is anisotropic in
many electrode materials --- the lattice misfit of lithium iron phosphate
differs markedly between its crystal axes~\citep{cogswell_coherency_2012}
--- yet dilatometry, measurements of particle size and any measurement
reduced to a radial profile report only the volume change. Diffraction
does resolve the anisotropy at the scale of the lattice, because each
reflection probes one crystal direction. At the scale of a particle,
resolving it requires a measurement that keeps the non-symmetric part of
the response: full-field displacement, as in digital image correlation,
or a strain field imaged within the particle, as coherent X-ray
diffraction provides~\citep{ulvestad_topological_2015}. This is also why
the worked example of Section~\ref{sec:constrained}, whose measurement
records $u_r(r,t)$, identifies only the scalar $\Omega$.

\subsection{Failure example III: the particle's centre, where the physics provides almost nothing}
\label{sec:resolution}

The two factors of the tensor product can also become small without
vanishing identically. The forward factor vanishes wherever the hidden field has a critical point,
such as a maximum, a minimum or a saddle, because its gradient is zero there.Nothing is then exactly invisible, but the
data say very little about the material near that point. Strictly this
is a question of resolution rather than identifiability; in practice it
can be decisive.

\begin{figure}[htbp]
  \centering
  \includegraphics[width=\textwidth]{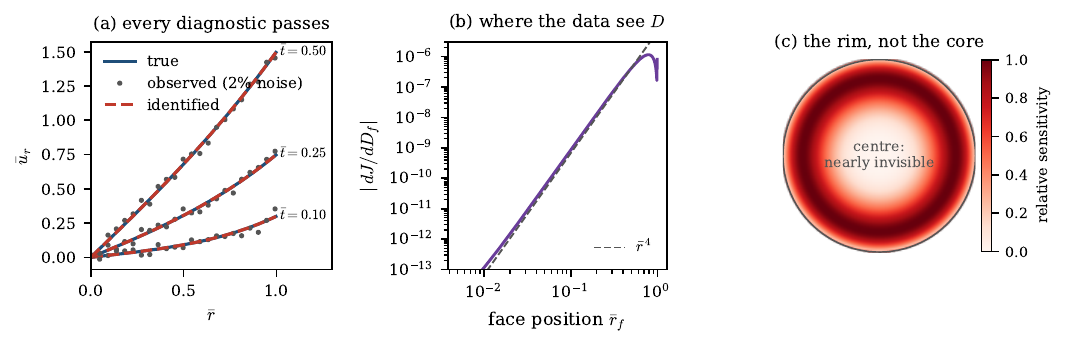}
  \caption{(a)~Inversion of the one-way coupled particle of
Section~\ref{sec:constrained}: the observable field at three times: true solution
    (solid), observations at $2\%$ noise (dots, every ninth shown), and
    the field reconstructed from the identified parameters (dashed).
    (b)~Sensitivity of the misfit to the diffusivity on each face, $|\mathrm{d}J/\mathrm{d}D_f|$
from the distributed gradient~\eqref{eq:ex1_dist_grad}, against face position at $N = 200$.
The sensitivity decays as $\bar{r}_f^{\,4}$ toward the centre and spans
nearly eight orders of magnitude across the radius. (c) The same relative
sensitivity, normalized by its maximum, mapped onto a cross-section of
the particle.}
  \label{fig:ex1}
\end{figure}

The particle of Section~\ref{sec:constrained} shows how severe the
effect can be (Figure~\ref{fig:scenarios}c). Lithium enters through the
surface, so the concentration has its minimum at the centre, where
$\nabla c$ vanishes. To ask where in the particle the measurement
resolves the diffusivity, we let it vary with radius, $D(r)$, and compute
the sensitivity at each radius. For a scalar diffusivity
\eqref{eq:grad_flux} reduces to a dot product, and for one that varies
with radius it becomes
\begin{equation}\label{eq:ex1_dist_grad}
  \frac{dJ}{dD(r)}
  = 4\pi r^{2} \int_{\timeint}
    \pd{\lambda_\shid}{r}\,\pd{c}{r}\;dt :
\end{equation}
the diffusivity at radius $r$ is seen through the product of the radial
gradients of the adjoint and of the concentration, weighted by the area
of the spherical shell on which it acts. Near the centre all three
factors vanish together. The area contributes $r^{2}$, and because the
concentration and the adjoint are both smooth and symmetric about the
centre, each radial gradient vanishes linearly there. The sensitivity
therefore falls as the fourth power of the radius. The computation
confirms it (Figure~\ref{fig:ex1}b): with one diffusivity per interior
face of the radial grid, the sensitivity decays as $\bar r^{\,3.89}$ over
$0.05 < \bar r < 0.5$, and spans nearly eight orders of magnitude between
centre and surface.

The diffusivity near the centre of a particle therefore cannot be
resolved from boundary displacement at any practical noise level, and no
regularization recovers it: a penalty term fills in the centre with its
prior, because the data have nothing to say there. The same loss of
information occurs in time. During a rest, as the concentration relaxes
toward uniform, $\nabla c$ vanishes everywhere and later data add
nothing about the diffusivity; the information lies in the transients.
Two consequences for experiments follow. A diffusivity that varies in
space can be resolved only where the experiment drives gradients, and a
symmetric loading never drives them at the centre. A diffusivity that
depends on concentration, $D(c)$, is less affected: as lithiation
proceeds, the concentration near the surface sweeps through the range of
interest, so the rim samples the law even though the core is never seen.

\subsection{Failure example IV: a neglected feedback, where the model is wrong}
\label{sec:model_error}

\begin{figure}[htbp]
  \centering
  \includegraphics[width=\textwidth]{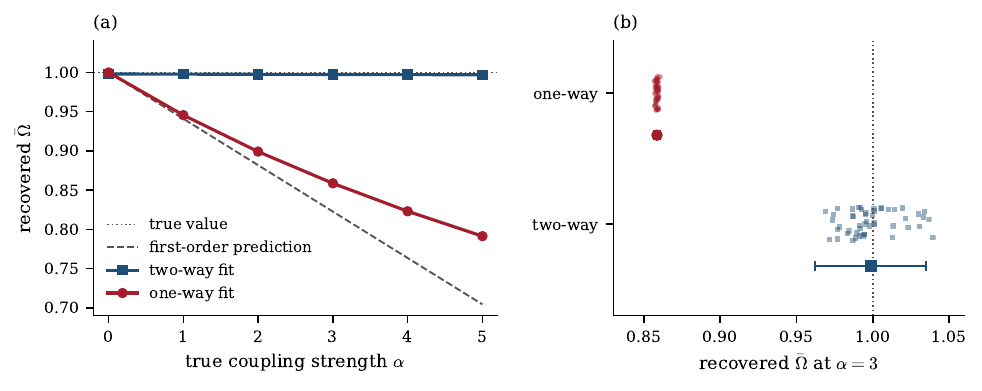}
  \caption{Model error in Example~2: data generated with the two-way model
and inverted with the one-way model ($\alpha$ fixed at zero) and with the
two-way model (all parameters free).
(a)~Recovered $\bar\Omega$ against the true coupling strength $\alpha$,
with the first-order prediction~\eqref{eq:bias_pred} of the one-way bias
(dashed). The two-way fit stays at the true value; the one-way fit falls
with $\alpha$, and the prediction is accurate for weak coupling but
overestimates the bias at stronger coupling.
(b)~Recovered $\bar\Omega$ over $50$ noise realizations at $\alpha = 3$
(points), with the mean $\pm 2$ standard deviations below each set. The
one-way estimates are tightly clustered $14\%$ below the true value; the
two-way estimates are centred on it with a spread $22$ times larger.}
  \label{fig:ex2_bias}
\end{figure}

The three failures so far concern what an experiment can see. The fourth
concerns what the model assumes. In the first three the gradient
vanished or nearly vanished; here it is present and points with
confidence, but toward a wrong answer. Consider a common simplification
in battery mechanics: neglecting the effect of stress on the reaction
kinetics (Figure~\ref{fig:scenarios}d). Data are generated with the
two-way model of Section~\ref{sec:arrhenius}, whose surface flux depends
on stress with coupling strength $\alpha$, and inverted twice: with the
one-way model, $\alpha$ fixed at zero and $(\bar\Omega, \bar D)$ free,
and with the two-way model, all three parameters free (Table~\ref{tab:ex2_bias} and
Figure~\ref{fig:ex2_bias}).

\begin{table}[htbp]
  \centering
  \renewcommand{\baselinestretch}{1.0}\footnotesize
  \renewcommand{\arraystretch}{1.15}
  \caption{Parameters recovered from two-way data at $2\%$ noise by the
    one-way and two-way models (one noise realization).}
  \label{tab:ex2_bias}
 \begin{tabular}{@{}c cc ccc@{}}
    \toprule
    & \multicolumn{2}{c}{one-way fit} & \multicolumn{3}{c}{two-way fit} \\
    \cmidrule(lr){2-3}\cmidrule(lr){4-6}
    $\alpha_{\mathrm{true}}$
      & $\bar\Omega$ & $\bar D$ & $\bar\Omega$ & $\bar D$ & $\alpha$ \\
    \midrule
    0 & 1.000 & 1.005 & 0.998 & 1.006 & $-0.03$ \\
    1 & 0.946 & 1.025 & 0.998 & 1.006 & $0.97$ \\
    2 & 0.899 & 1.043 & 0.997 & 1.006 & $1.97$ \\
    3 & 0.859 & 1.059 & 0.997 & 1.006 & $2.96$ \\
    4 & 0.823 & 1.073 & 0.997 & 1.006 & $3.96$ \\
    5 & 0.791 & 1.086 & 0.997 & 1.006 & $4.96$ \\
    \bottomrule
  \end{tabular}
\end{table}

Neglecting the feedback biases $\bar\Omega$ downward and $\bar D$ upward,
by amounts that grow with the coupling: at $\alpha = 3$, a coupling that
changes the surface displacement by $14.3\%$, the one-way model reports
$\bar\Omega$ low by $14.1\%$. The bias has a physical sign. For
$\alpha > 0$ the compressive surface stress throttles the influx, so less
lithium enters and the particle swells less. A model that ignores the
throttling can explain the smaller swelling only by a smaller expansion
per unit concentration, and the altered concentration profile by a
larger diffusivity.

The bias is invisible from the inversion itself. The one-way fit
converges normally, and its residual is $0.999$ of the noise level: the
misfit that the neglected feedback leaves behind is $7.5\%$ of the noise,
far below what a $\chi^{2}$ test on the $14\,400$ data points could
detect. The reason is geometric. Of the signature that the feedback
leaves in the data, all but $0.13\%$ of its energy can be reproduced by
changing $\Omega$ and $D$ --- it lies within $\ang{2}$ of what those two
parameters can produce --- so the one-way model absorbs almost the whole
effect into its parameters. The bias is the price of that absorption.

Comparison with the statistical scatter makes the point sharper
(Figure~\ref{fig:ex2_bias}b). Over $50$ noise realizations the one-way
fit scatters by $\sigma(\bar\Omega) = 8.3\times10^{-4}$, so its bias is
$170$ of its own standard deviations: the error bar that model reports is
a fiction. The two-way fit removes the bias, recovering $\bar\Omega$ and
$\bar D$ to better than $0.6\%$ and $\alpha$ to within $0.04$, but
$\alpha$ is poorly determined, $\sigma(\alpha) = 0.35$, and its
correlation with $\bar\Omega$ inflates $\sigma(\bar\Omega)$ to
$1.8\times10^{-2}$, a factor of $22$. Against that honest error bar the
one-way bias is still $7.8$ standard deviations. The choice is between
being precisely wrong and imprecisely right; what cannot be defended is
to fit the one-way model and quote its own uncertainty.

The adjoint can warn of the bias before any inversion is run. To first
order in the neglected coupling, fitting the simpler model shifts the
retained parameters by
\begin{equation}\label{eq:bias_pred}
  \delta p \approx \mathbf{H}_{pp}^{-1}\,\mathbf{H}_{p\alpha}\;\alpha ,
\end{equation}
where $\mathbf{H}_{pp}$ measures how strongly the data respond to the
retained parameters and $\mathbf{H}_{p\alpha}$ how much that response
overlaps with the response to the neglected coupling. Both are second
derivatives of the misfit, obtained here by differencing the adjoint
gradient at the one-way reference state, for the cost of a few gradient
evaluations. At the reference state the residual vanishes, so these second derivatives
reduce to products of sensitivities: each entry pairs the change in the
recorded data caused by one parameter with the change caused by another,
weighted by the inverse noise covariance. Physically, \eqref{eq:bias_pred} projects the effect of the
missing physics onto what the retained parameters can mimic --- the
mechanism behind the omitted-variable bias of statistics. For the
stress-dependent reaction it predicts $\delta\bar\Omega = -0.061\,\alpha$
and $\delta\bar D = +0.022\,\alpha$: the correct signs, and sizes within
$10\%$ of the actual bias for $\alpha \leq 1$. At stronger coupling it
overestimates, $18\%$ against $14\%$ at $\alpha = 3$, because the
stabilizing feedback saturates: the compressed surface throttles its own
influx, so the true bias grows more slowly than linearly. As a screening
test, the estimate is what matters. Here the predicted bias exceeds
three standard deviations of the one-way fit already at
$\alpha \approx 0.04$; beyond that the feedback must be modelled, however
good the fit looks.

\subsection{Solvable is not identifiable}\label{sec:solvable_identifiable}

The questions of Sections~\ref{sec:coupling} and~\ref{sec:identifiability}
are independent, and the four failure examples show it. The elastic
coupling of Section~\ref{sec:constrained} has a well-posed adjoint for
any stable material, yet it hides half of the expansion tensor when the
species enters through one face (Section~\ref{sec:forward_null}) and all
of its anisotropy when the measurement is symmetric
(Section~\ref{sec:obs_null}). The water thermometer near
\qty{4}{\degreeCelsius} has a solvable adjoint that carries no
information at all. And the one-way model of
Section~\ref{sec:model_error} is solvable, converges, and fits the data
to the noise level, while returning a biased answer. A verified gradient
and a converged optimization therefore certify nothing about
identifiability. Regularization does not help either: a penalty term
selects one point of an invisible set and reports it, without narrowing
the set. Identifiability has to be examined in its own right, and the
structure of the gradient --- what the measurement asks, multiplied by
what the physics provides --- shows where to look.

\section{Conclusions}\label{sec:conclusions}

\begin{enumerate}[label=\arabic*.,leftmargin=2.0em,itemsep=3pt]
  \item The adjoint problem of a coupled system reduces to a single
    operator, the coupling Jacobian corrected for feedback through the
    hidden field, and that operator alone decides solvability.
  \item Its type is fixed by the physics of the coupling. Free expansion
    gives a pointwise relation with strictly local information;
    expansion that is incompatible, and therefore constrained, gives an
    elliptic equilibrium problem that is solvable short of material
    instability and carries
    information globally; Arrhenius-type stress-dependent kinetics give a
    rank-one feedback confined to the boundary, whose Schur complement is
    the classical stress-assisted-diffusion formula; and an observable
    with its own dynamics gives a backward heat equation, causal in time
    and low-pass in space.
  \item The gradient sees a material tensor only through rank-one tensors
    built from the adjoint field and the gradient of the field the
    tensor multiplies. Two blind spots follow. When lithium enters
    through one face, a Poisson-compensated eigenstrain produces no
    displacement at all, so half of the eigenstrain tensor is invisible
    to every measurement. When the measurement is symmetric, anisotropy
    is invisible to it --- but not to a full-field measurement of the
    same symmetric state: symmetry of the measurement, not of the
    fields, hides it.
  \item Near critical points of the hidden field the sensitivity can
    collapse without vanishing: in an intercalating particle the
    sensitivity to the diffusivity decays as the fourth power of the
    radius and spans eight orders of magnitude.
  \item Solvability and identifiability are independent questions, so a
    verified gradient and a converged inversion certify nothing about
    what has been identified.
  \item Model error can dominate without trace. Neglecting a weak
    stress-dependent flux biased a recovered coefficient by $14\%$ while
    the inversion converged normally and reported an uncertainty some two
    hundred times smaller; identifying the coupling removed the bias at
    a forty-fold cost in precision.
\end{enumerate}

The analysis has limits. Gradient coupling, which produces a transport
adjoint, is not treated; the
conclusion that the feedback of Example~2 never makes the adjoint
singular belongs to that constitutive law; the geometries are idealized;
the noise is Gaussian with known covariance; and the identifiability
statements are first-order, local ones.

The practical message is nonetheless direct. To determine an anisotropic
eigenstrain an experiment must supply two things: concentration
gradients in more than one direction, and a measurement that resolves
non-symmetric deformation. Neither better optics nor more data can
substitute for either.

\appendix

\section{Discretization, verification and cost}\label{app:discrete}

\paragraph{Discretization.}
The radial problems of Sections~\ref{sec:constrained}
and~\ref{sec:arrhenius} use a conservative cell-centred finite volume
scheme on $N$ uniform cells. Fluxes are two-point and multiplied by the
face area $\bar r_f^{2}$, so the symmetry condition at the centre holds
automatically through the vanishing face area, and the surface influx
enters as a source independent of $\bar D$. Time integration is backward
Euler. The mechanics is discretized by second-order differences at cell
centres, with an odd ghost value at the origin and the traction-free
condition imposed through a ghost value at the surface; the surface
concentration is obtained by one-sided extrapolation. The slab of
Section~\ref{sec:timedep} uses second-order differences in depth, with
the adiabatic surface imposed through a ghost node, and backward Euler
in time. The plane-strain
computations of Figure~\ref{fig:nulls} use second-order differences on a
uniform square grid with prescribed boundary displacement.

\paragraph{Discrete adjoint.}
The adjoint is derived from the Lagrangian of the discrete equations and
swept backward through the time steps. The mechanical stiffness matrix
is factorized once; because it is symmetric, the same factorization
serves the forward and adjoint solves.

\begin{figure}[!htbp]
  \centering
  \includegraphics[width=\textwidth]{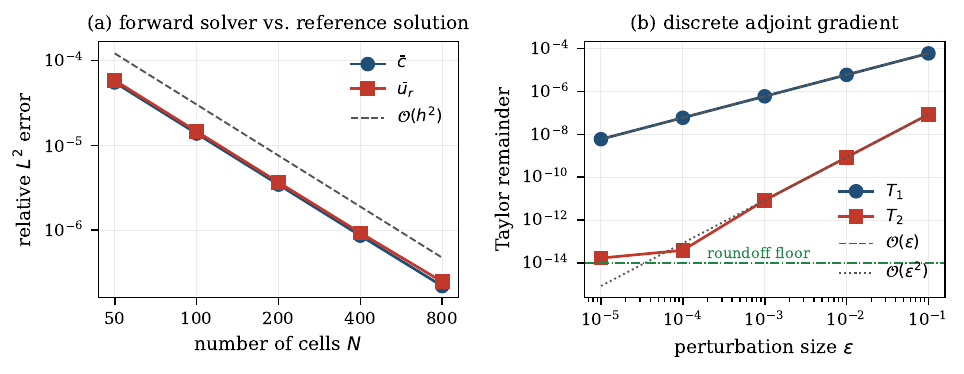}
  \caption{Verification for the particle of Section~\ref{sec:constrained}.(a)~Forward solver against the
    reference solution; both fields converge at $\mathcal{O}(h^{2})$.
    (b)~Taylor remainders for the discrete adjoint gradient.}
  \label{fig:verification}
\end{figure}

\paragraph{Verification.}
Both fields converge to the analytical solution for a sphere under
constant influx \citep{cheng_evolution_2009} at second order, with measured $L^{2}$ rates of
$2.00$, $2.00$, $2.00$, $1.97$ for $\bar c$ and $2.00$, $1.99$, $1.98$,
$1.91$ for $\bar u_r$ over $N = 50$ to $800$. The adjoint gradient
agrees with central finite differences to $8\times10^{-12}$ in
$\bar\Omega$ and $1\times10^{-6}$ in $\bar D$, the latter limited by
finite-difference truncation~\citep{nocedal_numerical_2006}. The Taylor
remainders converge at rates $1.000$ and $2.000$ over three decades
before $T_{2}$ saturates near $10^{-14}$, the double-precision floor for
an objective of order $10^{-2}$ (Figure~\ref{fig:verification});
saturation at the roundoff floor rather than at a discretization plateau
is the signature of an exact discrete adjoint. The distributed
parameterization of Section~\ref{sec:resolution} gives
second-order rates of $2.000$, the two-way problem of
Section~\ref{sec:arrhenius} rates between $1.999$ and $2.000$, and the
slab of Section~\ref{sec:timedep} a rate of $2.000$.

\paragraph{Cost.}
Table~\ref{tab:cost} reports measured timings for the distributed
parameterization, one diffusivity per interior face. The adjoint
gradient costs a fixed multiple of a forward solve, while the
finite-difference cost grows in proportion to the number of unknowns.

\begin{table}[htbp]
  \centering
  \small
  \caption{Cost of one forward solve, one combined objective-and-gradient
    evaluation by the discrete adjoint, and the speedup of the adjoint
    over finite differences, for $n_p = N-1$ face diffusivities and
    $N_t = 100$. Averages of five runs on one core.}
  \label{tab:cost}
  \makebox[\textwidth][c]{%
  \begin{tabularx}{\widetab}{@{}L{0.42} L{0.42} L{0.74} L{0.68} L{0.86} L{0.88}@{}}
    \toprule
    $N$ & $n_p$ & forward (ms) & adjoint (ms)
      & adjoint/forward & speedup over FD \\
    \midrule
    50  & 49  & 3.52 & 13.00 & 3.70 & 13.5 \\
    100 & 99  & 3.87 & 12.49 & 3.23 & 31.0 \\
    200 & 199 & 4.48 & 15.23 & 3.40 & 58.8 \\
    400 & 399 & 6.34 & 21.85 & 3.45 & 116.0 \\
    \bottomrule
  \end{tabularx}}
\end{table}

\section*{Acknowledgements}
This material is based upon work supported by the U.S. National Science
Foundation under Award No.~CMMI-2450006, through the Computational and
Data-Enabled Science and Engineering (CDS\&E) program, and under Award
No.~CMMI-2543158, through the Faculty Early Career Development Program
(CAREER). Any opinions, findings, and conclusions or recommendations
expressed in this material are those of the authors and do not
necessarily reflect the views of the National Science Foundation.
We thank Dr.~Royal Ihuaenyi and Professor Hongbo Zhao for constructive
comments, and Heyan Zhang for proofreading the manuscript.

\section*{Declaration of generative AI and AI-assisted technologies in the manuscript preparation process}
During the preparation of this work the authors used Claude and Claude
Science (Anthropic) as assistants. Once the authors had defined each
problem, these tools were used to carry out routine mathematical
derivations, to develop preliminary code, to write code for
visualization, and to polish the English of the manuscript. The authors
read, revised and validated all derivations and code; the discrete
adjoints were verified against finite differences as described
in~\ref{app:discrete}. The authors take full responsibility for the
accuracy and originality of the content.

\bibliographystyle{elsarticle-harv}
\bibliography{cas-refs}

\end{document}